\documentclass[aps,prb,reprint,twocolumn]{revtex4-2}
\usepackage[dvipdfmx]{graphicx}
\usepackage{graphicx,latexsym}
\usepackage[dvipdfmx]{color}
\usepackage[dvipsnames]{xcolor}
\definecolor{DarkGreen}{rgb}{0.0, 0.5, 0.0}
\usepackage[T1]{fontenc}
\usepackage[german,english]{babel}
\usepackage[colorlinks,citecolor=blue,linkcolor=blue,urlcolor=blue,linktocpage]{hyperref}
\usepackage{textcomp}
\usepackage{bm}
\usepackage{amsmath,amssymb,amsthm,amsfonts}
\usepackage{comment}
\usepackage{grffile}
\usepackage{cancel}
\usepackage{algpseudocode}
\usepackage{lipsum}
\usepackage{physics}
\usepackage{mathtools}

\newtheorem{theorem}{theorem}
\newtheorem{proposition}[theorem]{Proposition}

\renewcommand{\ket}[1]{| #1 \rangle}
\renewcommand{\bra}[1]{\langle #1 |}

\begin{document}
%
%
\title{A second tower of quantum many-body scar states from local commutators}
%
\author{Daiki Hashimoto}
\email{1225554@ed.tus.ac.jp}
\author{Masaya Kunimi}
\email{kunimi@rs.tus.ac.jp}
\author{Tetsuro Nikuni}
\email{nikuni@rs.tus.ac.jp}
\affiliation{Department of Physics, Tokyo University of Science, 1-3 Kagurazaka, 
Tokyo 162-8601,  Japan}
%
%
%
\date{\today}
%
\begin{abstract}
    Quantum many-body scar (QMBS) states often form an equally spaced tower of eigenstates described
    by a restricted spectrum generating algebra. 
    In several models, additional towers of exact eigenstates have been identified that are generated
    by the same ladder operator as the original QMBS tower, but from different root states.
    This motivates us to seek a systematic construction from the Hamiltonian, the ladder operator, and
    the original tower.
    In this work, 
    we develop a new method for constructing a second tower of eigenstates using operators derived
    from commutators between local terms of the ladder operator and the Hamiltonian. 
    We demonstrate that this construction reproduces previously known towers in the spin-1 XY, Fermi-Hubbard, DH,
    and domain-wall-conserving models.
    In the Onsager scar model, we obtain a tower of exact eigenstates whose wave functions coincide with
    those previously obtained for a different Hamiltonian using the Onsager algebra.
    Furthermore, applying the same method to a deformation of the trimer model yields a new tower of exact eigenstates. 
    For the six models, the bipartite entanglement entropy of the second-tower states grows at most
    logarithmically with system size. We derive local sufficient conditions for a class of SU(2) towers
    and give two examples where the construction fails.
\end{abstract}
\maketitle
\section{Introduction}\label{sec:Introduction}
The emergence of thermal equilibrium from microscopic dynamics is a longstanding problem in statistical mechanics, 
with roots in Boltzmann's work on the mechanical foundations of thermodynamics~\cite{boltzmann1872FurtherStudies,boltzmann1887} 
and von Neumann's formulation of quantum statistical mechanics~\cite{neumann1929BeweisErgodensatzes}.
In isolated quantum many-body systems, local observables can relax to thermal values despite the preservation of 
purity under unitary evolution.
The eigenstate thermalization hypothesis (ETH) provides a microscopic explanation for such thermalization~\cite{deutsch1991QuantumStatistical,srednicki1994ChaosQuantum}: 
within a fixed symmetry sector, expectation values of local observables in individual energy eigenstates approach 
their microcanonical averages in the thermodynamic limit.
For initial states with sufficiently narrow energy distributions, the ETH thus implies that the long-time averages
of local observables agree with thermal predictions~\cite{rigol2008ThermalizationIts}.
%
%

%
Advances in experiments with ultracold neutral atoms~\cite{greiner2002CollapseRevival,kinoshita2006QuantumNewtons,
hofferberth2007NonequilibriumCoherence}, trapped ions~\cite{smith2016ManybodyLocalization,clos2016TimeResolvedObservation,neyenhuis2017ObservationPrethermalization},
and superconducting quantum circuits~\cite{neill2016ErgodicDynamics,chen2021ObservationStrong,zhu2022ObservationThermalization}
have stimulated renewed interest in the thermalization
of isolated quantum many-body systems. 
Control over initial states and Hamiltonian parameters, together with measurements of local observables,
correlation functions, and entanglement, has enabled direct experimental investigations of nonequilibrium many-body dynamics~\cite{trotzky2012ProbingRelaxation,gring2012RelaxationPrethermalization,kuhnert2013MultimodeDynamics,adusmith2013PrethermalizationRevealed,langen2013LocalEmergence,islam2015MeasuringEntanglement,kaufman2016QuantumThermalization,cheneau2012LightconelikeSpreading,sherson2010SingleatomresolvedFluorescence,bakr2009QuantumGas,richerme2014NonlocalPropagation,jurcevic2014QuasiparticleEngineering,kaplan2020ManyBodyDephasing,xu2018EmulatingManyBody}. 
Thermalization, however, is not universal. In integrable systems, an extensive set of conserved quantities can prevent
relaxation to conventional thermal ensembles~\cite{cazalilla2006EffectSuddenly,rigol2007RelaxationCompletely,ilievski2015CompleteGeneralized,langen2015ExperimentalObservation}.
In interacting systems with disorder or quasiperiodic potentials, many-body localization has been proposed as a mechanism
for suppressing thermalization and retaining local memory of initial conditions~\cite{gornyi2005InteractingElectrons,basko2006MetalInsulator,oganesyan2007LocalizationInteracting,znidaric2008ManybodyLocalization,pal2010ManybodyLocalization,schreiber2015ObservationManybody}.
Hilbert space fragmentation can also obstruct thermalization when local constraints split conventional
symmetry sectors into exponentially many dynamically disconnected subspaces~\cite{pai2019LocalizationFractonic,sala2020ErgodicityBreaking,khemani2020LocalizationHilbert,moudgalya2022HilbertSpacea,moudgalya2020ThermalizationItsa}.
Quantum many-body scar (QMBS) states are atypical nonthermal eigenstates embedded in an otherwise
thermal spectrum of a nonintegrable Hamiltonian~\cite{shiraishi2017SystematicConstruction,turner2018QuantumScarred,turner2018WeakErgodicity,lin2019ExactQuantum}.
Interest in these states was stimulated by the observation of long-lived oscillations following a quench 
from a N\'eel state in a Rydberg atom array~\cite{bernien2017ProbingManybody}.
Subsequent theoretical studies connected these oscillations to a set of low-entanglement eigenstates of 
the effective model with approximately equal energy spacing and enhanced overlaps with the initial
state~\cite{turner2018QuantumScarred,turner2018WeakErgodicity}.
Analytical studies have also identified equally spaced towers of exact QMBS states in nonintegrable
models, such as Affleck--Kennedy--Lieb--Tasaki (AKLT) and spin-1 XY models~\cite{moudgalya2018ExactExcited,moudgalya2018EntanglementExact,schecter2019WeakErgodicity}.
Systematic methods for constructing such states include embedding methods~\cite{shiraishi2017SystematicConstruction},
approaches based on matrix product states~\cite{moudgalya2020LargeClasses}, and symmetry-based
constructions~\cite{pakrouski2020ManyBodyScars,odea2020TunnelsTowers,ren2021QuasisymmetryGroups,ren2022DeformedSymmetry}.
Commutant algebras have also been used to characterize families of Hamiltonians sharing prescribed
exact scar states~\cite{moudgalya2024ExhaustiveCharacterization}.
Approaches based on commutation relations between the Hamiltonian and a ladder operator~\cite{mark2020$ensurematheta$pairingStates,mark2020UnifiedStructure},
including the restricted spectrum generating algebra (RSGA) formalism~\cite{moudgalya2020$ensurematheta$pairingHubbard},
provide sufficient conditions for generating an equally spaced tower of eigenstates by repeatedly
applying the ladder operator to a root eigenstate.
In several models, additional towers of exact eigenstates have been identified that are generated
by the same ladder operator as an original tower, but from different root states~\cite{mark2020$ensurematheta$pairingStates,mark2020UnifiedStructure,shibata2020OnsagersScars,kunimi2024ProposalSimulating,mohapatra2026AdditionalQuantum}.
Some of these additional towers are known to form part of pyramid scar states.
These examples motivate us to investigate whether such additional towers can be constructed 
systematically from the Hamiltonian, the ladder operator, and the original tower.
Such a construction would provide a common way to reproduce known additional towers and 
search for new exact eigenstates.
In this work, we develop a method for constructing a second tower of eigenstates from a known
tower described by an RSGA.
We introduce an operator $\hat J^\dagger$, which we call the tower-bridge operator, constructed from
commutators between local terms of the Hamiltonian and local terms of the ladder operator.
Acting on the original root state, $\hat J^\dagger$ produces a candidate root for the second tower.
We establish sufficient conditions under which repeated application of the original ladder 
operator to this state generates an equally spaced tower of exact eigenstates.
This construction reproduces previously known towers in the spin-1 XY, Fermi-Hubbard, DH,
and domain-wall-conserving models~\cite{mark2020$ensurematheta$pairingStates,mark2020UnifiedStructure,kunimi2024ProposalSimulating,mohapatra2026AdditionalQuantum}.
In the Onsager scar model, we obtain a tower of exact eigenstates whose wave functions coincide with
those previously obtained for a different Hamiltonian using the Onsager algebra~\cite{shibata2020OnsagersScars}.
For a deformation of the trimer model, the same construction yields a new tower of exact eigenstates.
The rest of this paper is organized as follows.
In Sec.~\ref{sec:construction}, we review the RSGA formalism, derive sufficient conditions for constructing a second tower, and
introduce the tower-bridge operator.
In Sec.~\ref{sec:applications}, we apply our construction to six models hosting QMBS.
In Sec.~\ref{sec:summary}, we summarize our results and discuss future directions.
In Appendices~\ref{app:aklt} and~\ref{app:scalar_spin_chirality}, we show that the tower-bridge operator fails
to produce an eigenstate from the original root state in the AKLT model and from the first raised state of
the original tower in the scalar spin chirality model~\cite{sanadaQuantumManybodyScars2023}.
In Appendix~\ref{app:trimer_entanglement}, we show that the bipartite entanglement entropy of the second-tower
states in the six models grows at most logarithmically with system size.
In Appendix~\ref{app:su2_towers}, we derive local sufficient conditions for the construction in a class of
Hamiltonians with SU(2) towers.
\section{Construction from local commutators}\label{sec:construction}
Starting from a known tower described by an RSGA, we seek a second tower of eigenstates 
generated by the same ladder operator.
We first review the RSGA conditions and then establish sufficient conditions for constructing
such a tower.
We then introduce a candidate tower-bridge operator built from commutators between local terms
of the Hamiltonian and the ladder operator.
\subsection{Restricted spectrum generating algebra}
We briefly review the RSGA conditions for constructing an equally spaced tower of exact eigenstates~\cite{moudgalya2020$ensurematheta$pairingHubbard,mark2020$ensurematheta$pairingStates}.
Under these conditions, the nonzero states obtained by repeated application of a ladder operator
to a root eigenstate form such a tower.
Let $\hat H$ be a Hamiltonian, $\hat Q^\dagger$ a non-Hermitian operator, and $\ket{S_0}$ a 
normalized state.
We define the nested commutators recursively by
\begin{align}
    \hat H^{(0)} &\coloneq \hat H, \\
    \hat H^{(r+1)} &\coloneq [\hat H^{(r)}, \hat Q^\dagger], \quad (r \geq 0).
\end{align}
For a positive integer $m$ such that $(\hat Q^\dagger)^n\ket{S_0}\neq 0$ for $1 \leq n \leq m$,
the RSGA conditions read~\cite{moudgalya2020$ensurematheta$pairingHubbard,mark2020$ensurematheta$pairingStates}
\begin{align}
    \hat H\ket{S_0} &= E_0 \ket{S_0}, \\
    \hat H^{(1)}\ket{S_0} &= \mathcal{E} \hat Q^\dagger \ket{S_0}, \\
    \hat H^{(r)} \ket{S_0} &= 0 \quad (2 \leq r \leq m), \\
    \hat H^{(m+1)} &= 0,
\end{align}
where $E_0$ and $\mathcal{E}$ are real constants.
The last equality is an operator identity on the full Hilbert space, and $\ket{S_0}$ serves
as the root state.
Under these conditions, we define the unnormalized states $\ket{\tilde S_n}$ and their normalized
counterparts $\ket{S_n}$ by
\begin{align}
    \ket{\tilde S_n} &= (\hat Q^\dagger)^n \ket{S_0}, \\
    \ket{S_n} &= \frac{1}{\sqrt{\braket*{\tilde S_n}}} \ket{\tilde S_n},
\end{align}
where $\ket{\tilde S_n}$ is defined for all nonnegative integers $n$, and $\ket{S_n}$ is defined only when $\ket{\tilde S_n} \neq 0$.
The normalized states satisfy
\begin{align}
    \label{eq:first_tower_eigenvalue}
    \hat H\ket{S_n} &= (E_0 + n\mathcal{E})\ket{S_n}.
\end{align}
For $\mathcal{E} \neq 0$, these states form an equally spaced tower of exact eigenstates,
with $\hat Q^\dagger$ shifting the energy by $\mathcal{E}$ at each step.
For $\mathcal{E} = 0$, all these states have the same energy $E_0$.
The tower states satisfy
\begin{align}
    [\hat H,\hat Q^\dagger]\ket{S_n}
    &= \mathcal{E}\hat Q^\dagger\ket{S_n}.
\end{align}
Thus, the spectrum generating relation holds on the subspace
\begin{align}
    \mathcal{H}_{\mathrm{scar}} = \mathrm{span}\{\ket{S_n}\}_{n=0}^{n_\mathrm{max}},
\end{align}
where $n_{\mathrm{max}}$ is the largest integer $n$ such that $\ket{\tilde{S}_n} \neq 0$.
The RSGA conditions do not require the corresponding operator identity
$[\hat H,\hat Q^\dagger]=\mathcal{E}\hat Q^\dagger$
to hold on the full Hilbert space.
\subsection{Conditions for a second tower}
Starting from the tower $\ket{S_n}$ introduced above, we seek sufficient conditions on an
operator $\hat R^\dagger$ for the nonzero states $\hat R^\dagger \ket{S_n}$ to form a second
tower of exact eigenstates of $\hat H$.
We consider the tower of states obtained by repeatedly applying the same ladder operator
$\hat Q^\dagger$ to $\hat R^\dagger\ket{S_0}$.
\begin{proposition}
    \label{prop:second_tower}
    Let $\ket{S_n}$ be the tower introduced above, and let $\hat R^\dagger$ be an operator.
    Suppose that there exists a real constant $\gamma$, independent of $n$, such that
    \begin{align}
        \label{eq:second_tower_condition_1}
        [\hat H, \hat R^\dagger]\ket{S_n} &= \gamma \hat R^\dagger\ket{S_n}, \\
        \label{eq:second_tower_condition_2}
        [\hat R^\dagger, \hat Q^\dagger]\ket{S_n} &= 0,
    \end{align}
    for every state $\ket{S_n}$ in the original tower.
    Then, for every nonnegative integer $n$, the unnormalized states
    \begin{align}
        \label{eq:second_tower_states}
        \ket{\tilde T_n} &\coloneq \hat R^\dagger \ket{\tilde S_n}
        = (\hat Q^\dagger)^n \hat R^\dagger\ket{S_0}
    \end{align}
    satisfy
    \begin{align}
        \label{eq:second_tower_spectrum}
        \hat H\ket{\tilde T_n} &= (E_0 + \gamma + n\mathcal{E})\ket{\tilde T_n}.
    \end{align}
    Thus, every nonzero $\ket{\tilde T_n}$ is an exact eigenstate of $\hat H$, and the
    sequence is generated by the same ladder operator $\hat Q^\dagger$ as the original tower.
\end{proposition}
\begin{proof}
    Since $\ket{\tilde S_n}$ is proportional to $\ket{S_n}$, conditions \eqref{eq:second_tower_condition_1}
    and \eqref{eq:second_tower_condition_2} also hold for the unnormalized states.
    Using condition \eqref{eq:second_tower_condition_2}, we obtain
    \begin{align}
        \hat R^\dagger\ket{\tilde S_{n+1}} 
        &= \hat R^\dagger\hat Q^\dagger\ket{\tilde S_n} \notag \\
        &= \hat Q^\dagger \hat R^\dagger \ket{\tilde S_n}.
    \end{align}
    By repeatedly applying this relation, we find
    \begin{align}
        \ket{\tilde T_n}
        = \hat R^\dagger \ket{\tilde S_n}
        = (\hat Q^\dagger)^n \hat R^\dagger \ket{S_0}.
    \end{align}
    Furthermore, using condition \eqref{eq:second_tower_condition_1} and the eigenvalue equation
    \eqref{eq:first_tower_eigenvalue}, we obtain
    \begin{align}
        \hat H\ket{\tilde T_n}
        &= \hat H \hat R^\dagger \ket{\tilde S_n} \notag \\
        &= \hat R^\dagger \hat H\ket{\tilde S_n} + [\hat H,\hat R^\dagger] \ket{\tilde S_n} \notag\\
        &= (E_0 + n\mathcal{E} + \gamma) \hat R^\dagger\ket{\tilde S_n} \notag \\
        &= (E_0 + n\mathcal{E} + \gamma) \ket{\tilde T_n}.
    \end{align}
    Thus, every nonzero $\ket{\tilde T_n}$ is an exact eigenstate of $\hat H$, and these states
    are generated by the same ladder operator $\hat Q^\dagger$.
\end{proof}
Conditions \eqref{eq:second_tower_condition_1} and \eqref{eq:second_tower_condition_2} alone do not
guarantee that the resulting tower is distinct from the original one.
This must be checked separately.

To clarify the connection with the multiladder restricted spectrum generating
algebra (MLRSGA)~\cite{hashimoto2026ConstructionAsymptotic}, we rewrite
conditions \eqref{eq:second_tower_condition_1} and
\eqref{eq:second_tower_condition_2} in the following equivalent form:
\begin{align}
    [\hat H,\hat R^\dagger]\ket{S_0}
    &= \gamma\hat R^\dagger\ket{S_0}, \\
    [\hat R^\dagger,\hat Q^\dagger]\ket{S_n}
    &= 0, \\
    \bigl[[\hat H,\hat R^\dagger],\hat Q^\dagger\bigr]\ket{S_n}
    &= 0,
\end{align}
where the last two relations hold for every state $\ket{S_n}$ in the
original tower.
Indeed, the third relation allows us to commute
$[\hat H,\hat R^\dagger]$ through successive applications of
$\hat Q^\dagger$ on the original tower.
Conversely, the third relation follows directly from
conditions \eqref{eq:second_tower_condition_1} and
\eqref{eq:second_tower_condition_2}.
In the two-ladder MLRSGA, both
$[\hat R^\dagger,\hat Q^\dagger]=0$ and
$[[\hat H,\hat R^\dagger],\hat Q^\dagger]=0$
are required to hold as operator identities.
Here, we require these commutation relations to hold only on the
original tower.
Furthermore, we do not impose any conditions on repeated applications
of $\hat R^\dagger$ to the root state.
In the following subsection, we construct a candidate operator $\hat J^\dagger$ from local commutators.
\subsection{Construction of the tower-bridge operator}
We consider a one-dimensional chain of $L$ sites with periodic boundary conditions and assume that
the Hamiltonian $\hat H$ and the ladder operator $\hat Q^\dagger$ can be written as
\begin{align}
    \hat H&= \hat H_0 + \hat H_{\mathrm{SG}}, \\
    \hat H_0 &= \sum_{j=1}^L \hat h_j, \\
    \hat Q^\dagger &= \sum_{j=1}^L \hat q^\dagger_j,
\end{align}
where $\hat h_j$ and $\hat q^\dagger_j$ are local operators with spatial ranges of $O(L^0)$.
Site indices are understood modulo $L$.
We further assume that $\hat H_0$ annihilates all states in the original RSGA tower,
\begin{align}
    \hat H_0 \ket{\tilde{S}_n} = 0 \quad (\forall n \geq 0).
\end{align}
This condition does not require the individual local terms $\hat h_j$ to annihilate the tower states.
In integrable spin chains, boost operators constructed by weighting local operators by their site positions
are used to generate higher conserved charges recursively~\cite{bargheer2009LongrangeDeformations,grabowski1995StructureConservation,hokkyo2026IntegrabilitySingle}.
Inspired by this construction, we consider the following
identity: 
\begin{align}
    \left[\sum_k k\hat q^\dagger_k, \hat H_0\right] - \left[\hat Q^\dagger, \sum_j j\hat h_j\right]
    =\sum_{j,k}(k-j)[\hat q^\dagger_k, \hat h_j].
\end{align}
Replacing $k-j$ by the signed local displacement $a$ under periodic boundary conditions, we define the 
candidate tower-bridge operator as
\begin{align}
    \label{eq:tower_bridge_operator}
    \hat J^\dagger \coloneq \sum_{j=1}^L \sum_a a[\hat q^\dagger_{j+a}, \hat h_j],
\end{align}
where $a$ denotes the signed local displacement from site $j$ to site $j+a$, with site indices
understood modulo $L$.
The sum over $a$ includes only the finite set of displacements for which the supports of the two local
operators can overlap.
Unlike the position-weighted commutators above, this definition uses local relative displacements
and is compatible with periodic boundary conditions.
The operator $\hat J^\dagger$ defined in Eq.~\eqref{eq:tower_bridge_operator} is a candidate for
generating a second tower.
The RSGA conditions for $\hat Q^\dagger$, together with the assumption $\hat H_0\ket{S_n}=0$, do not
generally imply conditions \eqref{eq:second_tower_condition_1} and \eqref{eq:second_tower_condition_2}.
Therefore, these conditions must be verified for each model to apply the proposition derived above.
When a second tower generated by $\hat Q^\dagger$ is already known, we can alternatively examine
whether $\hat J^\dagger\ket{S_0}$ is proportional to its root state.
This identifies the root state produced by our construction without requiring a separate verification
of the sufficient conditions.
In the AKLT model, the candidate root state $\hat J^\dagger\ket{S_0}$ fails to be an eigenstate of $\hat H$ 
(Appendix~\ref{app:aklt}).
In the scalar spin chirality model, $\hat J^\dagger \ket{S_0}$ is an exact eigenstate, and condition~\eqref{eq:second_tower_condition_1}
fails on the first raised state $\hat Q^\dagger \ket{S_0}$ (Appendix~\ref{app:scalar_spin_chirality}).
In the following section, we apply this construction to several models with QMBS towers.
\section{Applications}\label{sec:applications}
In this section, we apply the local-commutator construction of Eq.~\eqref{eq:tower_bridge_operator} to
six models: spin-1 XY, Fermi-Hubbard, DH, domain-wall-conserving, Onsager scar, and trimer models.
For the first four models, we show that $\hat J^\dagger\ket{S_0}$ is proportional to the root state
of a previously known second tower of exact eigenstates, which we reproduce by repeatedly applying $\hat Q^\dagger$.
For the Onsager scar model, we obtain a tower of exact eigenstates whose wave functions coincide with
those previously obtained for a different Hamiltonian using the Onsager algebra~\cite{shibata2020OnsagersScars}.
For the deformed trimer model, we construct a previously unknown second tower by explicitly verifying conditions
\eqref{eq:second_tower_condition_1} and \eqref{eq:second_tower_condition_2} for the operator
$\hat J^\dagger$.
For all six models, Appendix~\ref{app:trimer_entanglement} shows that the bipartite entanglement entropy of 
the second-tower states grows at most logarithmically with system size.
Throughout this section, the notation for operators and parameters is understood to be model-specific.
\subsection{Spin-1 XY model}
We first consider the spin-1 XY model with nearest-neighbor interactions~\cite{schecter2019WeakErgodicity}.
For a periodic chain with an even number $L$ of sites, we write the Hamiltonian as
\begin{align}
    \hat H &= \hat H_0 + \hat H_{\mathrm{SG}}, \\
    \hat H_0 &= \sum_{j=1}^L \hat h_j, \\
    \hat h_j &= J\left(\hat S^x_j\hat S^x_{j+1} + \hat S^y_j \hat S^y_{j+1}\right), \\
    \hat H_{\mathrm{SG}} &= h\sum_{j=1}^L \hat S^z_j + D\sum_{j=1}^L (\hat S^z_j)^2.
\end{align}
Here, $\hat S^\alpha_j$ ($\alpha = x, y, z$) denotes the spin-1 operator at site $j$, and $J$, $h$, and $D$
are the exchange coupling, the magnetic field, and the single-ion anisotropy strength, respectively.
The spin-1 XY model hosts a QMBS tower satisfying the RSGA conditions with the ladder operator and the 
root state given by
\begin{align}
    \hat Q^\dagger &= \sum_{j=1}^L \hat q^\dagger_j, \\
    \hat q^\dagger_j &= \frac{(-1)^j}{2} (\hat S^+_j)^2, \\
    \ket{S_0} &= \bigotimes_{j=1}^L \ket{-}_j,
\end{align}
where $\hat S^+_j \coloneq \hat S^x_j + i\hat S^y_j$ and $\ket{+}_j$, $\ket{0}_j$, $\ket{-}_j$ are the local
computational basis states with $\hat S^z_j$ eigenvalues $+1$, $0$, and $-1$, respectively.
The normalized QMBS states are given by
\begin{align}
    \ket{S_n} = \frac{1}{n!\sqrt{\binom{L}{n}}} (\hat Q^\dagger)^n \ket{S_0},
\end{align}
where $n=0,1,\ldots,L$.
The state $\ket{S_n}$ is a superposition of all spin configurations with $n$ sites in $\ket{+}$ and 
$L-n$ sites in $\ket{-}$, with coefficients of equal magnitude.
The tower states $\ket{S_n}$ ($n=0,1,\ldots, L$) satisfy
\begin{align}
    \hat H_0 \ket{S_n} &= 0, \\
    \hat H \ket{S_n} &= \left[h(2n-L) + DL\right]\ket{S_n}.
\end{align}
Thus, the energy spacing of the tower is $\mathcal{E}=2h$.
We now construct the tower-bridge operator $\hat J^\dagger$ using Eq.~\eqref{eq:tower_bridge_operator}.
Since $\hat q^\dagger_{j+a}$ acts on site $j+a$ and $\hat h_j$ acts on sites $j$ and $j+1$, only the term
with $a=1$ contributes to $\hat J^\dagger$.
Using the commutation relation $[(\hat S^+_j)^2, \hat S^-_j] = 2\{\hat S^+_j, \hat S^z_j\}$,
we obtain
\begin{align}
    \hat J^\dagger &= \sum_{j=1}^L [\hat q^\dagger_{j+1}, \hat h_j] \notag \\
                   &= \frac{J}{4} \sum_{j=1}^L (-1)^{j+1} \hat S^+_j [(\hat S^+_{j+1})^2, \hat S^-_{j+1}] \notag\\
                   &= \frac{J}{2} \sum_{j=1}^L (-1)^{j+1} \hat S^+_j\{\hat S^+_{j+1}, \hat S^z_{j+1}\},
    \label{eq:tower_bridge_spin1xy}
\end{align}
where $\{A,B\}\coloneq AB+BA$ denotes the anticommutator.
To simplify the action of $\hat J^\dagger$ on the original scar subspace, we rewrite the
anticommutator as $\{\hat S^+_j, \hat S^z_j\} = \hat S^+_j (2\hat S^z_j + 1)$,
where we have used $[\hat S^z_j, \hat S^+_j]=\hat S^+_j$.
Since the original tower states contain only the local spin states with $S^z_j=\pm 1$, and
$\hat S^+_j \ket{+}_j = 0$, we have
\begin{align}
    \{\hat S^+_j, \hat S^z_j\} \hat P_{\mathrm{scar}} = -\hat S^+_j \hat P_{\mathrm{scar}},
\end{align}
where $\hat P_{\mathrm{scar}}$ denotes the projection operator onto the original scar subspace $\mathcal{H}_{\mathrm{scar}}$.
Equation~\eqref{eq:tower_bridge_spin1xy} thus gives
\begin{align}
    \hat J^\dagger \hat P_{\mathrm{scar}} = \frac{J}{2} \sum_{j=1}^L (-1)^j \hat S^+_j \hat S^+_{j+1} \hat P_{\mathrm{scar}}.
\end{align}
Since $[\hat Q^\dagger, \hat S^+_j]=0$, the states generated by $\hat J^\dagger$ take the form
\begin{align}
    \ket{\tilde T_n} &= \hat J^\dagger \ket{\tilde S_n} \notag \\
                     &= \frac{J}{2} \sum_{j=1}^L (-1)^j \hat S^+_j \hat S^+_{j+1} (\hat Q^\dagger)^n \ket{S_0} \notag\\
                     &= \frac{J}{2} (\hat Q^\dagger)^n \sum_{j=1}^L (-1)^j \hat S^+_j \hat S^+_{j+1} \ket{S_0}\notag \\
                     &= J(\hat Q^\dagger)^n \sum_{j=1}^L (-1)^j \ket{-,\ldots,0_j,0_{j+1},\ldots,-}.
\end{align}
These states coincide, up to an overall factor, with the tower reported by Mark and Motrunich~\cite{mark2020$ensurematheta$pairingStates} 
and the $r=1$ tower reported by Mohapatra \textit{et al}.~\cite{mohapatra2026AdditionalQuantum}.
It follows from these previous results that $\hat H_0\ket{\tilde T_n}=0$.
Since each nonzero $\ket{\tilde T_n}$ has exactly two sites with $S^z_j = 0$ and has total 
magnetization $2n+2-L$, we have
\begin{align}
    E_n^{(2)} = h(2n+2-L) + D(L-2),
\end{align}
where $n=0,1,\ldots,L-2$.
Thus, our construction reproduces the previously known second tower with the same energy spacing
$\mathcal{E}=2h$ as the original tower.
\subsection{Fermi-Hubbard model}
We next consider the Fermi-Hubbard model with bond-charge interactions, also known as the
Hirsch model~\cite{mark2020$ensurematheta$pairingStates}.
For a periodic chain of even length $L$, we decompose the Hamiltonian as $\hat H=\hat H_0+\hat H_{\mathrm{SG}}$,
where
\begin{align}
    \hat H_0 &= \sum_{j=1}^L \hat h_j, \\
    \hat h_j &= -\sum_{\sigma\in\{\uparrow,\downarrow\}} \left[J-J_c (\hat n_{j,-\sigma} + \hat n_{j+1,-\sigma})\right] \notag\\
             &\indent\indent\indent\indent\indent\indent\times \left(\hat c^\dagger_{j,\sigma}\hat c_{j+1,\sigma} + 
             \hat c^\dagger_{j+1,\sigma}\hat c_{j,\sigma}\right), \\
    \hat H_{\mathrm{SG}} &= U\sum_{j=1}^L \hat n_{j,\uparrow} \hat n_{j,\downarrow} - \mu \sum_{j=1}^L \sum_{\sigma\in\{\uparrow,\downarrow\}} \hat n_{j,\sigma}.
\end{align}
Here, $\hat c_{j,\sigma}$ annihilates a fermion with spin $\sigma\in\{\uparrow,\downarrow\}$ at
site $j$, $\hat n_{j,\sigma}\coloneq \hat c^\dagger_{j,\sigma}\hat c_{j,\sigma}$, and $-\sigma$
denotes the opposite spin to $\sigma$.
The parameters $J$, $J_c$, $U$, and $\mu$ are the hopping amplitude, the bond-charge interaction
strength, the on-site interaction strength, and the chemical potential, respectively.
The $\eta$-pairing states~\cite{yang1989PairingOffdiagonal} remain exact eigenstates in the presence of the bond-charge interaction~\cite{mark2020$ensurematheta$pairingStates}.
The model satisfies the RSGA-1 conditions with the ladder operator and the root state given by
\begin{align}
    \hat Q^\dagger &= \sum_{j=1}^L \hat q^\dagger_j, \\
    \hat q^\dagger_j &= (-1)^j \hat c^\dagger_{j,\uparrow} \hat c^\dagger_{j,\downarrow}, \\
    \ket{S_0} &= \ket{\mathrm{vac}},
\end{align}
where $\ket{\mathrm{vac}}$ denotes the vacuum state satisfying $\hat c_{j,\sigma}\ket{\mathrm{vac}}=0$
for all $j$ and $\sigma$.
The normalized $\eta$-pairing states are given by
\begin{align}
    \ket{S_n} = \frac{1}{n!\sqrt{\binom{L}{n}}} (\hat Q^\dagger)^n \ket{S_0},
\end{align}
where $n=0,1,\ldots,L$.
The state $\ket{S_n}$ is a superposition of all configurations with $n$ doubly occupied sites and
$L-n$ empty sites, with coefficients of equal magnitude.
In particular, these states contain no singly occupied sites.
They satisfy
\begin{align}
    \hat H_0\ket{S_n} &= 0, \\
    \hat H\ket{S_n} &= n(U-2\mu)\ket{S_n}.
\end{align}
The energy spacing of the tower is thus $\mathcal{E}=U-2\mu$.
As in the spin-1 XY model, only the term with $a=1$ contributes to the tower-bridge operator
in Eq.~\eqref{eq:tower_bridge_operator}.
To evaluate its action on the original scar subspace, we note that the $\eta$-pairing states
consist of configurations containing only empty and doubly occupied sites.
The nonzero action of $\hat h_j$ on these configurations produces two singly occupied
sites at $j$ and $j+1$.
Consequently, we have
\begin{align}
    \hat q^\dagger_{j+1} \hat h_j \hat P_{\mathrm{scar}} = 0.
\end{align}
On the other hand, $\hat h_j \hat q^\dagger_{j+1}$ acts nontrivially only when both sites
$j$ and $j+1$ are initially empty, in which case the hopping amplitude is $-(J-J_c)$.
We therefore obtain
\begin{align}
    &\hat h_j\hat q^\dagger_{j+1}\hat P_{\mathrm{scar}}\notag \\
    &= -(J-J_c) \sum_\sigma \hat c^\dagger_{j,\sigma}\hat c_{j+1,\sigma}\hat q^\dagger_{j+1}\hat P_{\mathrm{scar}}\notag \\
    &= (-1)^j (J-J_c) \left(\hat c^\dagger_{j,\uparrow}\hat c^\dagger_{j+1,\downarrow} - \hat c^\dagger_{j,\downarrow}\hat c^\dagger_{j+1,\uparrow}
    \right) \hat P_{\mathrm{scar}}.
\end{align}
Combining these results, we find
\begin{align}
    &\hat J^\dagger\hat P_{\mathrm{scar}}\notag \\
    &= \sum_{j=1}^L [\hat q^\dagger_{j+1}, \hat h_j]\hat P_{\mathrm{scar}} \notag\\
    &= -(J-J_c) \sum_{j=1}^L (-1)^j \left(\hat c^\dagger_{j,\uparrow}\hat c^\dagger_{j+1,\downarrow} - \hat c^\dagger_{j,\downarrow}\hat c^\dagger_{j+1,\uparrow}\right)
    \hat P_{\mathrm{scar}}.
    \label{eq:tower_bridge_fermi_hubbard}
\end{align}
Since $\hat J^\dagger \hat P_{\mathrm{scar}}=0$ for $J=J_c$, we assume $J\neq J_c$ 
in the following.
Since $\hat Q^\dagger$ commutes with each pair-creation term in Eq.~\eqref{eq:tower_bridge_fermi_hubbard},
the states generated by $\hat J^\dagger$ take the form
\begin{align}
    &\ket{\tilde T_n}\notag \\
    &= \hat J^\dagger \ket{\tilde S_n} \notag \\
    &= -(J-J_c) \notag \\
    &\indent\indent\times \sum_{j=1}^L (-1)^j \left(\hat c^\dagger_{j,\uparrow}\hat c^\dagger_{j+1,\downarrow}
        -\hat c^\dagger_{j,\downarrow}\hat c^\dagger_{j+1,\uparrow} \right)
        (\hat Q^\dagger)^n \ket{S_0} \notag \\
    &= -(J-J_c) (\hat Q^\dagger)^n \notag \\
    &\indent\indent\times \sum_{j=1}^L (-1)^j \left(\hat c^\dagger_{j,\uparrow}\hat c^\dagger_{j+1,\downarrow}
        -\hat c^\dagger_{j,\downarrow}\hat c^\dagger_{j+1,\uparrow} \right) \ket{S_0}.
\end{align}
These states coincide, up to an overall factor, with the singlet tower reported by Mark and Motrunich~\cite{mark2020$ensurematheta$pairingStates}.
It follows from their results that $\hat H_0\ket{\tilde T_n}=0$.
Since each nonzero $\ket{\tilde T_n}$ contains exactly $n$ doubly occupied sites and two
singly occupied sites, the corresponding energy eigenvalues are
\begin{align}
    E_n^{(2)} = nU - 2\mu (n+1),
\end{align}
where $n=0,1,\ldots,L-2$.
Thus, our construction reproduces the previously known singlet tower with the same energy
spacing $\mathcal{E} = U-2\mu$ as the original $\eta$-pairing tower.
\subsection{DH model}
We next consider the spin-1/2 DH model, which consists of the Dzyaloshinskii-Moriya (DM) interaction and 
the Zeeman term~\cite{kodama2023SpinParity,kunimi2024ProposalSimulating}.
For a periodic chain of even length $L$, we write the Hamiltonian as $\hat H=\hat H_0 + \hat H_{\mathrm{SG}}$, where
\begin{align}
    \hat H_0 &= \sum_{j=1}^L \hat h_j, \\
    \hat h_j &= D\hat S_j^x \left(\hat S^z_{j-1} - \hat S^z_{j+1}\right), \\
    \hat H_{\mathrm{SG}} &= -h\sum_{j=1}^L \hat S^z_j.
\end{align}
Here, $\hat S^\alpha_j$ ($\alpha = x,y,z$) denotes the spin-1/2 operator at site $j$, and $D$ and $h$ are
the strengths of the DM interaction and the magnetic field, respectively.
The DH model satisfies the RSGA-1 conditions with the ladder operator and the root state given by
\begin{align}
    \hat Q^\dagger &= \sum_{j=1}^L \hat q^\dagger_j, \\
    \hat q^\dagger_j &= \hat P_{j-1} \hat S^+_j \hat P_{j+1}, \\
    \ket{S_0} &= \bigotimes_{j=1}^L \ket{\downarrow}_j,
\end{align}
where $\hat P_j\coloneq 1/2 - \hat S^z_j$ is the projection operator onto the down-spin state at site $j$,
$\hat S^+_j \coloneq \hat S^x_j + i\hat S^y_j$, and $\ket{\uparrow}$ and $\ket{\downarrow}$ are the local
computational basis states with $\hat S^z_j$ eigenvalues $1/2$ and $-1/2$, respectively.
The normalized QMBS states are given by
\begin{align}
    \ket{S_n} &= \frac{1}{n!\sqrt{\mathcal{N}(L,n)}} (\hat Q^\dagger)^n \ket{S_0}, \\
    \mathcal{N}(L,n) &= \frac{L}{L-n}\binom{L-n}{n},
\end{align}
where $n=0,1,\ldots, \lfloor L/2 \rfloor$.
The state $\ket{S_n}$ is an equal-weight superposition of all spin configurations with $n$ up spins
and no adjacent up spins.
These states satisfy
\begin{align}
    \hat H_0\ket{S_n} &= 0, \\
    \hat H\ket{S_n} &= h\left(\frac{L}{2} - n\right)\ket{S_n}.
\end{align}
Thus, the energy spacing of the tower is $\mathcal{E} = -h$.
In the DH model, the supports of $\hat q^\dagger_{j+a}$ and $\hat h_j$ overlap for $a=0,\pm 1,\pm 2$.
The commutators for $a=\pm 2$ vanish because the operators at the overlapping site commute, while
the term with $a=0$ has zero weight.
Equation~\eqref{eq:tower_bridge_operator} therefore reduces to
\begin{align}
    \hat J^\dagger = \sum_{j=1}^L \left([\hat q^\dagger_{j+1}, \hat h_j] - [\hat q^\dagger_{j-1}, \hat h_j]\right).
\end{align}
Using $\hat S^x_j \hat P_j = \hat S^+_j / 2$ and $\hat P_j \hat S^x_j = \hat S^-_j / 2$, we obtain
\begin{align}
    \hat q^\dagger_{j+1} \hat h_j &= \frac{D}{2} (1-\hat P_{j-1}) \hat S^-_j \hat S^+_{j+1} \hat P_{j+2}, \\
    \hat h_j\hat q^\dagger_{j+1} &= -\frac{D}{2}\hat P_{j-1} \hat S^+_j \hat S^+_{j+1}\hat P_{j+2}.
\end{align}
Since the original tower states contain no adjacent up spins, we have 
$(1-\hat P_{j-1})\hat S^-_j \hat P_{\mathrm{scar}}=0$.
Hence,
\begin{align}
    [\hat q^\dagger_{j+1}, \hat h_j]\hat P_{\mathrm{scar}} = \frac{D}{2}\hat P_{j-1} \hat S^+_j \hat S^+_{j+1}\hat P_{j+2}\hat P_{\mathrm{scar}}.
\end{align}
Similarly, we find
\begin{align}
    [\hat q^\dagger_{j-1}, \hat h_j]\hat P_{\mathrm{scar}}
    = -\frac{D}{2} \hat P_{j-2} \hat S^+_{j-1} \hat S^+_j \hat P_{j+1} \hat P_{\mathrm{scar}}.
\end{align}
Combining these results and relabeling the site indices, we obtain
\begin{align}
    \hat J^\dagger\hat P_{\mathrm{scar}}
    = D\sum_{j=1}^L \hat P_{j-1}\hat S^+_j \hat S^+_{j+1}\hat P_{j+2}\hat P_{\mathrm{scar}}.
    \label{eq:tower_bridge_dh}
\end{align}
The operator in Eq.~\eqref{eq:tower_bridge_dh} creates two adjacent up spins on four consecutive
down-spin sites.
Applying Eq.~(\ref{eq:tower_bridge_dh}) to $|\tilde{S}_n\rangle$, we obtain
%
\begin{align}
    \ket{\tilde T_n}
    &= \hat J^\dagger\ket{\tilde S_n} \notag \\
    &= D\sum_{j=1}^L \hat P_{j-1} \hat S^+_j \hat S^+_{j+1} \hat P_{j+2} (\hat Q^\dagger)^n \ket{S_0}.
\end{align}
Each nonzero $|\tilde{T}_n\rangle$ is an equal-weight superposition of all spin configurations containing one domain of two consecutive up spins and $n$ isolated up spins.
%
Since the operators $\hat P_{j-1} \hat S^+_j \hat S^+_{j+1} \hat P_{j+2}$ commute with $\hat Q^\dagger$,
we can rewrite these states as
\begin{align}
    \ket{\tilde T_n}
    &= D(\hat Q^\dagger)^n \sum_{j=1}^L \hat P_{j-1} \hat S^+_j \hat S^+_{j+1} \hat P_{j+2} \ket{S_0} \notag \\
    &= D(\hat Q^\dagger)^n \sum_{j=1}^L \ket{\downarrow, \ldots, \uparrow_j, \uparrow_{j+1}, \ldots, \downarrow}.
\end{align}
These states coincide, up to normalization, with the pyramid states $\ket{S_{n+1,1}}$ reported by Kunimi
{\it et al}.~\cite{kunimi2024ProposalSimulating}.
It follows from their results that $\hat H_0\ket{\tilde T_n}=0$.
Since each state contains $n+2$ up spins, the corresponding energy eigenvalues are
\begin{align}
    E_n^{(2)} = h\left(\frac{L}{2} - n - 2\right),
\end{align}
where $n=0,1,\ldots,\lfloor (L-3)/2 \rfloor$.
Thus, the tower-bridge operator reproduces a second tower belonging to the previously known pyramid of 
QMBS states.
\subsection{Domain-wall-conserving model}
We next consider the domain-wall-conserving (DWC) model introduced by Iadecola and Schecter~\cite{iadecola2020QuantumManybody}.
For a periodic chain of even length $L$, we write the Hamiltonian as $\hat H=\hat H_0+\hat H_{\mathrm{SG}}$, where
\begin{align}
    \hat H_0 &= \sum_{j=1}^L \hat h_j, \\
    \hat h_j &= J\hat S^x_j \left(1-4\hat S^z_{j-1} \hat S^z_{j+1}\right), \\
    \hat H_{\mathrm{SG}} &= -h \sum_{j=1}^L \hat S^z_j + J_z\sum_{j=1}^L \hat S^z_j \hat S^z_{j+1}.
\end{align}
Here, $\hat S^\alpha_j$ ($\alpha = x,y,z$) denotes the spin-1/2 operator at site $j$, and $J$, $h$, and
$J_z$ are the strengths of the constrained spin-flip term, the Zeeman term, and the Ising interaction, 
respectively.
The local term $\hat h_j$ flips the spin at site $j$ only when its two neighboring spins are antiparallel,
thereby conserving the total number of domain walls.
The DWC model satisfies the RSGA-1 conditions with the ladder operator and the root state given by
\begin{align}
    \hat Q^\dagger &= \sum_{j=1}^L \hat q^\dagger_j, \\
    \hat q^\dagger_j &= (-1)^j \hat P_{j-1} \hat S^+_j \hat P_{j+1}, \\
    \ket{S_0} &= \bigotimes_{j=1}^L \ket{\downarrow}_j,
\end{align}
where $\hat P_j \coloneq 1/2 - \hat S^z_j$ is the projection operator onto the down-spin state at site $j$.
As in the DH model, the normalized QMBS states are given by
\begin{align}
    \ket{S_n} &= \frac{1}{n!\sqrt{\mathcal{N} (L,n)}} (\hat Q^\dagger)^n \ket{S_0}, \\
    \mathcal{N}(L,n) &= \frac{L}{L-n}\binom{L-n}{n},
\end{align}
where $n=0,1,\ldots,L/2$.
The state $\ket{S_n}$ is a superposition of all spin configurations with $n$ isolated up spins, with
coefficients of equal magnitude.
The only difference from the corresponding states in the DH model is that each up spin on an odd-numbered
site contributes a factor of $-1$ to the coefficient.
These states satisfy the following relations:
\begin{align}
    \hat H_0\ket{S_n} &= 0, \\
    \hat H\ket{S_n} &= \left[h\left(\frac{L}{2} - n\right) + J_z\left(\frac{L}{4} - n\right) \right]
    \ket{S_n}.
\end{align}
Thus, the energy spacing of the tower is $\mathcal{E} = -h - J_z$.
As in the DH model, only the terms with $a=\pm 1$ contribute to the tower-bridge operator in 
Eq.~\eqref{eq:tower_bridge_operator}, yielding
\begin{align}
    \hat J^\dagger = \sum_{j=1}^L \left([\hat q^\dagger_{j+1}, \hat h_j]
        -[\hat q^\dagger_{j-1}, \hat h_j]\right).
\end{align}
To evaluate these commutators, we rewrite the local Hamiltonian term as
\begin{align}
    \hat h_j
    &= 2J\hat S^x_j\left[\hat P_{j-1}(1-\hat P_{j+1}) + (1-\hat P_{j-1})\hat P_{j+1}\right].
\end{align}
Using $\hat S^x_j\hat P_j=\hat S^+_j/2$ and $\hat P_j\hat S^x_j=\hat S^-_j/2$, we obtain
\begin{align}
    \hat q^\dagger_{j+1} \hat h_j
    &= J(-1)^{j+1} (1-\hat P_{j-1}) \hat S^-_j \hat S^+_{j+1} \hat P_{j+2}, \\
    \hat h_j \hat q^\dagger_{j+1}
    &= J(-1)^{j+1}\hat P_{j-1} \hat S^+_j \hat S^+_{j+1}\hat P_{j+2}.
\end{align}
Since the original tower states contain no adjacent up spins, the first expression vanishes when acting on
these states.
Thus,
\begin{align}
    [\hat q^\dagger_{j+1}, \hat h_j]\hat P_{\mathrm{scar}}
    = J(-1)^j \hat P_{j-1} \hat S^+_j \hat S^+_{j+1} \hat P_{j+2} \hat P_{\mathrm{scar}}.
\end{align}
Similarly, we find
\begin{align}
    [\hat q^\dagger_{j-1}, \hat h_j]\hat P_{\mathrm{scar}}
    = J(-1)^j \hat P_{j-2} \hat S^+_{j-1} \hat S^+_j \hat P_{j+1} \hat P_{\mathrm{scar}}.
\end{align}
Combining these results and relabeling the site indices, we obtain
\begin{align}
    \hat J^\dagger \hat P_{\mathrm{scar}}
    = 2J \sum_{j=1}^L (-1)^j \hat P_{j-1} \hat S^+_j \hat S^+_{j+1} \hat P_{j+2} \hat P_{\mathrm{scar}}.
    \label{eq:tower_bridge_dwc}
\end{align}
As in the DH model, the local operators $\hat P_{j-1}\hat S^+_j \hat S^+_{j+1} \hat P_{j+2}$ commute with
$\hat Q^\dagger$.
The states generated by the tower-bridge operator are therefore given by
\begin{align}
    \ket{\tilde T_n}
    &= \hat J^\dagger \ket{\tilde S_n} \notag \\
    &= 2J \sum_{j=1}^L (-1)^j \hat P_{j-1} \hat S^+_j \hat S^+_{j+1} \hat P_{j+2} (\hat Q^\dagger)^n
    \ket{S_0} \notag \\
    &= 2J(\hat Q^\dagger)^n \sum_{j=1}^L (-1)^j \ket{\downarrow,\ldots,\uparrow_j,\uparrow_{j+1},\ldots,
    \downarrow}.
\end{align}
The state $\ket{\tilde T_n}$ is a superposition of all spin configurations containing one domain of two
consecutive up spins and $n$ isolated up spins, with coefficients of equal magnitude.
Each up-spin domain starting at site $j$ contributes a sign factor $(-1)^j$.
These states coincide, up to an overall factor, with the pyramid scar states 
$\ket{S_{n+1,1}^{\mathrm{pyr}}}$ reported by Mark {\it et al}.~\cite{mark2020UnifiedStructure}.
It follows from their results that $\hat H_0\ket{\tilde T_n}=0$.
Since each configuration contains $n+2$ up spins and $2(n+1)$ domain walls, the corresponding energy
eigenvalues are
\begin{align}
    E_n^{(2)} = h\left(\frac{L}{2} - n - 2\right) + J_z \left(\frac{L}{4} - n - 1\right),
\end{align}
where $n=0,1,\ldots,L/2-2$.
Thus, our construction reproduces a second tower of the previously known pyramid of QMBS states with the
same energy spacing $\mathcal{E} = -h - J_z$ as the original tower.
\subsection{Onsager scar model}
We next consider a particular case of the spin-1/2 Onsager scar model introduced by Shibata {\it et al}.~\cite{shibata2020OnsagersScars},
retaining only the perturbation proportional to $c_j^{(2)}$ in their construction.
The same bulk Hamiltonian was also studied in its spinless-fermion representation by Gotta {\it et~al}.~\cite{gotta2022ExactManybody}.
For a periodic chain of even length $L$, we write the Hamiltonian as $\hat H=\hat H_0 + \hat H_{\mathrm{SG}}$, where
\begin{align}
    \hat H_0 &= \sum_{j=1}^L \hat h_j, \\
    \hat h_j &= -2J\left(\hat S^x_j \hat S^x_{j+1} + \hat S^y_j \hat S^y_{j+1} \right), \\
    \hat H_{\mathrm{SG}} &= -h \sum_{j=1}^L \hat S^z_j + 2J_c \sum_{j=1}^L \hat D_j.
\end{align}
Here, $\hat S^\alpha_j$ ($\alpha = x,y,z$) denotes the spin-1/2 operator at site $j$, and $J$, $h$, and
$J_c$ are the strengths of the XY interaction, the Zeeman term, and the three-site interaction, 
respectively.
The local projection operator $\hat D_j$ is defined by
\begin{align}
    \hat D_j &\coloneq \ket{\chi_j}\bra{\chi_j} \notag\\
    &= \left(\frac{1}{2}+\hat S^z_j\right)
    \left(\frac{1}{4}
        + \hat S^x_{j-1}\hat S^x_{j+1}\right. \notag \\
    &\left.\indent\indent\indent\indent\indent\indent\indent+ \hat S^y_{j-1}\hat S^y_{j+1}
        - \hat S^z_{j-1}\hat S^z_{j+1}\right), \\
    \ket{\chi_j} &\coloneq \frac{1}{\sqrt{2}} \left(\ket{\uparrow_{j-1}\uparrow_j\downarrow_{j+1}}
        + \ket{\downarrow_{j-1}\uparrow_j\uparrow_{j+1}}\right).
\end{align}
The operator $\hat D_j$ projects onto the symmetric superposition of the two configurations
$\ket{\uparrow\uparrow\downarrow}$ and $\ket{\downarrow\uparrow\uparrow}$ on three consecutive sites
and annihilates their antisymmetric superposition.
It acts as the identity on all other sites.
The Onsager scar model satisfies the RSGA-2 conditions with the ladder operator and the root state given
by
\begin{align}
    \hat Q^\dagger &= \sum_{j=1}^L \hat q^\dagger_j, \\
    \hat q^\dagger_j &= (-1)^j \hat S^+_j \hat S^+_{j+1}, \\
    \ket{S_0} &= \bigotimes_{j=1}^L \ket{\downarrow}_j.
\end{align}
For $0 \leq n < L/2$, the normalized QMBS states are given by
\begin{align}
    \ket{S_n} &= \frac{1}{n!\sqrt{\mathcal{N}(L,n)}} (\hat Q^\dagger)^n \ket{S_0}, \\
    \mathcal{N} (L,n) &= \frac{L}{L-n}\binom{L-n}{n}.
\end{align}
The state $\ket{S_n}$ is a superposition of all spin configurations with $2n$ up spins forming clusters of
even length, with coefficients of equal magnitude.
Each pair of up spins created by $\hat q^\dagger_j$ contributes a sign factor $(-1)^j$.
For $n=L/2$, the fully polarized up-spin state is obtained when $L$ is a multiple of four, whereas
$(\hat Q^\dagger)^{L/2}\ket{S_0}=0$ otherwise.
The QMBS states satisfy
\begin{align}
    \hat H_0\ket{S_n} &= 0, \\
    \hat D_j \ket{S_n} &= 0 \quad (\forall j), \\
    \hat H\ket{S_n} &= h \left(\frac{L}{2} - 2n \right)\ket{S_n}.
\end{align}
Thus, the energy spacing of the tower is $\mathcal{E} = -2h$.
In the present model, $\hat q^\dagger_{j+a}$ and $\hat h_j$ have overlapping supports only for $a = 0, \pm 1$.
Since the term with $a=0$ has zero weight, Eq.~\eqref{eq:tower_bridge_operator} reduces to
\begin{align}
    \hat J^\dagger = \sum_{j=1}^L \left([\hat q^\dagger_{j+1}, \hat h_j] - [\hat q^\dagger_{j-1}, \hat h_j] \right).
\end{align}
Substituting the expressions for $\hat q^\dagger_j$ and  $\hat h_j$ and using $[\hat S^+_j, \hat S^-_j]=2\hat S^z_j$,
we obtain
\begin{align}
    [\hat q^\dagger_{j+1}, \hat h_j]
    &= -2J(-1)^{j+1} \hat S^+_j \hat S^z_{j+1} \hat S^+_{j+2}, \\
    [\hat q^\dagger_{j-1}, \hat h_j]
    &= -2J(-1)^{j-1} \hat S^+_{j-1} \hat S^z_j \hat S^+_{j+1}.
\end{align}
Combining these expressions and relabeling the site indices, we find
\begin{align}
    \hat J^\dagger &= 4J\sum_{j=1}^L (-1)^j \hat S^+_j \hat S^z_{j+1} \hat S^+_{j+2}.
    \label{eq:tower_bridge_onsager}
\end{align}
The tower-bridge operator in Eq.~\eqref{eq:tower_bridge_onsager} is proportional to the Onsager-algebra element
$Q^+_2$ introduced by Shibata {\it et al}.~\cite{shibata2020OnsagersScars}.
Using $[\hat S^z_j,\hat S^+_j]=\hat S^+_j$ and $(\hat S^+_j)^2=0$, we find
\begin{align}
    [\hat S^+_j \hat S^z_{j+1}\hat S^+_{j+2}, \hat S^+_k \hat S^+_{k+1}] = 0
\end{align}
for all $j$ and $k$.
Therefore, the commutation relation
\begin{align}
    [\hat J^\dagger, \hat Q^\dagger] = 0
\end{align}
holds as an operator identity, and condition \eqref{eq:second_tower_condition_2} is satisfied.
The states generated by $\hat J^\dagger$ are thus given by
\begin{align}
    \ket{\tilde T_n}
    &= \hat J^\dagger (\hat Q^\dagger)^n \ket{S_0} \notag \\
    &= (\hat Q^\dagger)^n \hat J^\dagger \ket{S_0} \notag \\
    &= -2J(\hat Q^\dagger)^n \sum_{j=1}^L (-1)^j \hat S^+_j \hat S^+_{j+2} \ket{S_0}.
\end{align}
These states coincide, up to an overall factor, with the states $(Q^+_1)^n Q^+_2 \ket{S_0}$ obtained from the
two-parameter coherent state introduced in Ref.~\cite{shibata2020OnsagersScars}.
The commutation relation between $\hat H_0$ and $\hat J^\dagger$ follows from the Onsager symmetry of $\hat H_0$
\footnote{
The Onsager algebra is an infinite-dimensional Lie algebra generated by two operators satisfying the Dolan--Grady
relations.
The Onsager symmetry of $\hat H_0$ implies that it commutes with all elements of the Onsager algebra, including
$Q^+_\ell \propto \sum_{j=1}^L (-1)^j \hat S^+_j \left(\prod_{k=j+1}^{j+\ell -1} \hat S^z_k\right)\hat S^+_{j+\ell}$
~\cite{shibata2020OnsagersScars}.
In particular, $\hat Q^\dagger \propto Q^+_1$ and $\hat J^\dagger \propto Q^+_2$.
}:
\begin{align}
    [\hat H_0, \hat J^\dagger] = 0.
\end{align}
Furthermore, since $\hat J^\dagger$ raises the total magnetization by two, we obtain
\begin{align}
    \left[-h\sum_{j=1}^L \hat S^z_j, \hat J^\dagger \right]
    = -2h \hat J^\dagger.
\end{align}
It remains to evaluate the contribution from the three-site interaction.
To this end, we decompose $\hat Q^\dagger$ as
\begin{align}
    \hat Q^\dagger
    &= \hat Q_{\mathrm{loc},j}^\dagger + \hat Q^\dagger_{\mathrm{out},j}, \\
    \hat Q^\dagger_{\mathrm{loc},j}
    &\coloneq \sum_{k=j-2}^{j+1} (-1)^k \hat S^+_k \hat S^+_{k+1},
\end{align}
where $\operatorname{supp}(\hat Q^\dagger_{\mathrm{loc},j}) = \{j-2, j-1, j, j+1, j+2\}$ and 
$\hat Q^\dagger_{\mathrm{out},j}$ acts only outside $\operatorname{supp}(\hat D_j) = \{j-1,j,j+1\}$.
These two operators commute because both are sums of products of spin-raising operators.
Direct calculations give
\begin{align}
    \bra{\chi_j} \hat Q^\dagger_{\mathrm{loc},j}
    &= \frac{(-1)^j}{\sqrt{2}} (\hat S^+_{j-2} -\hat S^+_{j+2}) \bra{\downarrow_{j-1}\uparrow_j \downarrow_{j+1}}, \\
    \bra{\chi_j} (\hat Q^\dagger_{\mathrm{loc},j})^m
    &= 0 \quad (m\geq  2).
\end{align}
On the other hand, the root state $\hat J^\dagger\ket{S_0}$ satisfies
\begin{align}
    \bra{\chi_j} \hat J^\dagger \ket{S_0} &= 0, \\
    \bra{\downarrow_{j-1} \uparrow_j \downarrow_{j+1}} \hat J^\dagger \ket{S_0}
                                          &= -2J (-1)^j (\hat S^+_{j-2} + \hat S^+_{j+2}) \ket{S_0^{(\bar j)}},
\end{align}
where $\ket{S_0^{(\bar j)}}$ denotes the fully down-polarized state on all sites except $j-1$, $j$, and $j+1$.
It follows that
\begin{align}
    &\bra{\chi_j}\hat Q^\dagger_{\mathrm{loc},j} \hat J^\dagger \ket{S_0} \notag \\
    &= -\sqrt{2}J (\hat S^+_{j-2} - \hat S^+_{j+2}) (\hat S^+_{j-2} + \hat S^+_{j+2}) \ket{S_0^{(\bar j)}} \notag \\
    &= 0.
\end{align}
Consequently, expanding $(\hat Q^\dagger)^n$ using the above decomposition, we obtain
\begin{align}
    \bra{\chi_j}(\hat Q^\dagger)^n \hat J^\dagger \ket{S_0} &= 0, \\
    \hat D_j \hat J^\dagger \ket{\tilde S_n} &= 0.
\end{align}
Combining this result with $\hat D_j\ket{S_n}=0$, we find
\begin{align}
    [\hat D_j, \hat J^\dagger]\hat P_{\mathrm{scar}} = 0
\end{align}
for all $j$.
Therefore,
\begin{align}
    [\hat H, \hat J^\dagger] \hat P_{\mathrm{scar}}
    = -2h\hat J^\dagger \hat P_{\mathrm{scar}},
\end{align}
which establishes condition \eqref{eq:second_tower_condition_1} with $\gamma = -2h$.
It follows from Proposition~\ref{prop:second_tower} that the nonzero states $\ket{\tilde T_n}$ form a tower of exact
eigenstates with energy eigenvalues
\begin{align}
    E_n^{(2)} = h\left(\frac{L}{2} - 2n - 2 \right), \quad 0\leq n \leq 2\left\lfloor\frac{L}{4}\right\rfloor - 2.
\end{align}
Thus, the tower-bridge construction yields a second tower with the same energy spacing $\mathcal{E} = -2h$ as the original
tower, even in the presence of the three-site interaction considered here.
\subsection{Trimer model}
Finally, we consider a deformation of the trimer model introduced by Gotta {\it et al}.~\cite{gotta2022ExactManybody}.
Starting from the spin representation of their Hamiltonian with $J=0$ under the Jordan-Wigner transformation, we add a 
diagonal interaction that counts isolated up spins.
We impose periodic boundary conditions on the spin-1/2 chain of even length $L \geq 12$.
The Hamiltonian is written as $\hat H = \hat H_0 + \hat H_{\mathrm{SG}}$, where
\begin{align}
    \hat H_0 &= \sum_{j=1}^L \hat h_j, \\
    \hat h_j &= -t \left[\alpha \hat S^+_{j-1}\hat S^-_j + (1-\alpha)\hat S^+_j \hat S^-_{j+1} \right.\notag \\
             &\indent\indent\indent\indent\indent\indent\left. + \hat S^+_{j-1} \hat n_j \hat S^-_{j+1} + \mathrm{h.c.} \right]
             +v\hat A_j, \\
        \hat H_{\mathrm{SG}} &= -h\sum_{j=1}^L \hat S^z_j,
\end{align}
with
\begin{align}
    \hat n_j &\coloneq \frac{1}{2} + \hat S^z_j, \\
    \hat A_j &\coloneq (1-\hat n_{j-1}) \hat n_j (1-\hat n_{j+1}).
\end{align}
Here, $t$, $v$, and $h$ are the strengths of the hopping terms, the diagonal interaction, and the Zeeman term, respectively. We assume $t\neq 0$.
The operator $\hat A_j$ projects onto the local configuration $\ket{\downarrow_{j-1}\uparrow_j\downarrow_{j+1}}$.
The real parameter $\alpha$ specifies how the nearest-neighbor hopping terms are distributed among the local terms $\hat h_j$.
Although $\hat H_0$ is independent of $\alpha$, the tower-bridge operator constructed from $\hat h_j$ generally depends on this
parameter.
The deformed trimer model satisfies the RSGA-2 conditions (RSGA-1 for $v=0$) with the ladder operator and the root state
given by
\begin{align}
    \hat Q^\dagger &= \sum_{j=1}^L \hat q^\dagger_j, \\
    \hat q^\dagger_j &= (-1)^{j-1} \hat S^+_{j-1} \hat S^+_j \hat S^+_{j+1}, \\
    \ket{S_0} &= \bigotimes_{j=1}^L \ket{\downarrow}_j.
\end{align}
The normalized QMBS states are given by
\begin{align}
    \ket{S_n}
    &= \frac{1}{n!\sqrt{\mathcal{N}(L,n)}} (\hat Q^\dagger)^n \ket{S_0}, \\
    \mathcal{N}(L,n)
    &= \begin{cases}
        \displaystyle\frac{L}{L-2n}\binom{L-2n}{n}, & 3n < L,\vspace{0.5em}\\
        9, & 3n = L,
    \end{cases}
\end{align}
where $0 \leq n \leq \lfloor L/3 \rfloor$.
For $3n < L$, the state $\ket{S_n}$ is a superposition of all spin configurations with $3n$ up spins forming
clusters whose lengths are integer multiples of three, with coefficients of equal magnitude.
Each trimer created by $\hat q^\dagger_j$ contributes a sign factor $(-1)^{j-1}$.
For $3n=L$, the three possible trimer coverings of the fully polarized up-spin state contribute with the same sign, 
resulting in the normalization factor $\mathcal{N}(L,n)=9$.
As in the undeformed trimer model ($v=0$), the hopping terms in $\hat H_0$ annihilate $\ket{S_n}$.
Furthermore, since none of the spin configurations appearing in $\ket{S_n}$ contains an isolated up spin,
we have $\hat A_j\ket{S_n}=0$ for all $j$.
Consequently, the original QMBS tower remains unchanged for arbitrary $v$, and the states satisfy
\begin{align}
    \hat H_0\ket{S_n} &= 0, \\
    \hat H\ket{S_n} &= h\left(\frac{L}{2} - 3n \right)\ket{S_n}.
\end{align}
Thus, the energy spacing of the tower is $\mathcal{E}=-3h$.
Let us construct the tower-bridge operator for the deformed trimer model.
Since both $\hat q^\dagger_j$ and $\hat h_j$ act on three consecutive sites, Eq.~\eqref{eq:tower_bridge_operator} reduces to
\begin{align}
    \hat J^\dagger = \sum_{j=1}^L \sum_{a=-2}^2 a[\hat q^\dagger_{j+a}, \hat h_j].
\end{align}
To evaluate the action of $\hat J^\dagger$ on $\ket{S_0}$, we introduce the operators
\begin{align}
    \hat B^\dagger_1
    &\coloneq \sum_{j=1}^L (-1)^j \hat S^+_j \hat S^+_{j+1} \hat S^+_{j+3}, \\
    \hat B^\dagger_2
    &\coloneq \sum_{j=1}^L (-1)^j \hat S^+_j \hat S^+_{j+2} \hat S^+_{j+3}.
\end{align}
Since $\hat h_j\ket{S_0} = 0$, the action of each local commutator on $\ket{S_0}$ reduces to
\begin{align}
    [\hat q^\dagger_{j+a}, \hat h_j]\ket{S_0} = -\hat h_j \hat q^\dagger_{j+a} \ket{S_0}.
\end{align}
Evaluating the contributions from the three hopping terms separately, we obtain
\begin{align}
    &\sum_{j=1}^L \sum_{a\in\{-2,1\}} a
    [\hat q^\dagger_{j+a}, \hat S^+_{j-1} \hat S^-_j + \mathrm{h.c.}]\ket{S_0}\notag \\
    &\indent= (2\hat B^\dagger_1 + \hat B^\dagger_2)\ket{S_0}, \\
    &\sum_{j=1}^L \sum_{a\in\{-1,2\}} a
    [\hat q^\dagger_{j+a}, \hat S^+_j \hat S^-_{j+1} + \mathrm{h.c.}]\ket{S_0}\notag \\
    &\indent= (\hat B^\dagger_1 + 2\hat B^\dagger_2)\ket{S_0}, \\
    &\sum_{j=1}^L \sum_{a\in\{-1,1\}} a
    [\hat q^\dagger_{j+a}, \hat S^+_{j-1} \hat n_j \hat S^-_{j+1} + \mathrm{h.c.}]\ket{S_0} \notag \\
    &\indent= (\hat B^\dagger_1 + \hat B^\dagger_2)\ket{S_0}.
\end{align}
The diagonal interaction does not contribute to $\hat J^\dagger\ket{S_0}$ because $\hat A_j$ annihilates both
$\ket{S_0}$ and $\hat q^\dagger_k\ket{S_0}$ for all $j$ and $k$.
Combining these results yields
\begin{align}
    \hat J^\dagger \ket{S_0}
    = -t \left[(2+\alpha) \hat B^\dagger_1 + (3-\alpha) \hat B^\dagger_2 \right]\ket{S_0}.
    \label{eq:tower_bridge_trimer_root}
\end{align}
As will be shown below, $\hat J^\dagger$ commutes with $\hat Q^\dagger$.
Since $\hat B^\dagger_1$ and $\hat B^\dagger_2$ also commute with $\hat Q^\dagger$, Eq.~\eqref{eq:tower_bridge_trimer_root}
can be extended to the entire original scar subspace as
\begin{align}
    \hat J^\dagger \hat P_{\mathrm{scar}}
    = -t \left[(2+\alpha) \hat B^\dagger_1 + (3-\alpha) \hat B^\dagger_2 \right] \hat P_{\mathrm{scar}}.
    \label{eq:tower_bridge_trimer}
\end{align}
We first verify condition \eqref{eq:second_tower_condition_2}.
Since $[\hat q^\dagger_j, \hat q^\dagger_k]=0$ for all $j$ and $k$, the Jacobi identity yields
\begin{align}
    [\hat J^\dagger, \hat Q^\dagger]
    =\frac{1}{2}\sum_{j=1}^L \sum_{a,b=-2}^2 (a+b)[[\hat q^\dagger_{j+a}, \hat h_j], \hat q^\dagger_{j+b}].
\end{align}
For each hopping term in $\hat h_j$, the double commutators vanish because any additional trimer creation operator
acting nontrivially on the first commutator contains a raising operator at an already raised site,
yielding $(\hat S^+_j)^2=0$.
For the diagonal interaction $\hat A_j$, the only nonvanishing double commutators are
\begin{align}
    [[\hat q^\dagger_{j-2}, \hat A_j], \hat q^\dagger_{j+2}]
    &=[[\hat q^\dagger_{j+2}, \hat A_j], \hat q^\dagger_{j-2}]\notag \\
    &= -\hat S^+_{j-3} \hat S^+_{j-2} \hat S^+_{j-1} \hat n_j \hat S^+_{j+1} \hat S^+_{j+2} \hat S^+_{j+3}.
\end{align}
Since $a+b=0$ for both contributions, we obtain
\begin{align}
    [\hat J^\dagger, \hat Q^\dagger] = 0
\end{align}
for arbitrary $\alpha$ and $v$.
Thus, condition \eqref{eq:second_tower_condition_2} is satisfied.
To verify condition \eqref{eq:second_tower_condition_1}, we set $\alpha = 1/2$ and $v=t$ and define
\begin{align}
    \hat B^\dagger &\coloneq \hat B^\dagger_1 + \hat B^\dagger_2, \\
    \hat K_1 &\coloneq [\hat H_0, \hat Q^\dagger],\\
    \hat K_2 &\coloneq [\hat K_1, \hat Q^\dagger].
\end{align}
As discussed above, the hopping terms do not contribute to the second commutator $\hat K_2$, and hence
\begin{align}
    \hat K_2 = 2t \sum_{j=1}^L \hat S^+_{j-3} \hat S^+_{j-2} \hat S^+_{j-1} \hat n_j \hat S^+_{j+1} \hat S^+_{j+2} \hat S^+_{j+3}.
\end{align}
From $(\hat S^+_j)^2=0$, we obtain
\begin{align}
    [\hat K_2, \hat Q^\dagger] = [\hat K_2, \hat B^\dagger] = 0.
\end{align}
The hopping terms in $\hat H_0$ acting on $\hat B^\dagger\ket{S_0}$ yield $-t \hat B^\dagger \ket{S_0}$, whereas the three-site
interaction yields $t\hat B^\dagger\ket{S_0}$ because each configuration contains exactly one isolated up spin.
Therefore, $\hat H_0 \hat B^\dagger \ket{S_0}=0$.
Furthermore, direct calculation gives
\begin{align}
    \hat K_1 \hat B^\dagger \ket{S_0}
    &= t\sum_{j=1}^L \left[ -\prod_{b=0}^5 \hat S^+_{j+b} - \prod_{b=-1}^4 \hat S^+_{j+b} \right. \notag \\
    &\indent\indent\indent\indent\indent \left. + \prod_{b=-3}^2 \hat S^+_{j+b} + \prod_{b=-2}^3 \hat S^+_{j+b} \right] \ket{S_0} \notag \\
    &=0.
\end{align}
Together with $\hat K_2\ket{S_0}=0$ and $[\hat K_2, \hat B^\dagger]=0$, these relations yield
\begin{align}
    \hat H_0 \ket{\tilde T_0} = \hat K_1 \ket{\tilde T_0} = \hat K_2 \ket{\tilde T_0} = 0,
\end{align}
where $\ket{\tilde T_0}= \hat J^\dagger \ket{S_0}$.
Since $[\hat K_2, \hat Q^\dagger]=0$, we have
\begin{align}
    \hat H_0(\hat Q^\dagger)^n
    &= (\hat Q^\dagger)^n \hat H_0 + n(\hat Q^\dagger)^{n-1} \hat K_1 + \binom{n}{2} (\hat Q^\dagger)^{n-2} \hat K_2,
\end{align}
where terms with negative powers are omitted.
Applying this identity to $\ket{\tilde T_0}$ yields
\begin{align}
    \hat H_0(\hat Q^\dagger)^n \ket{\tilde T_0} = 0.
\end{align}
Since $\hat H_0\hat P_{\mathrm{scar}}=0$ and $[\hat H_{\mathrm{SG}}, \hat J^\dagger] = -3h \hat J^\dagger$,
we obtain
\begin{align}
    [\hat H, \hat J^\dagger] \hat P_{\mathrm{scar}} = -3h \hat J^\dagger \hat P_{\mathrm{scar}}.
\end{align}
Thus, both conditions \eqref{eq:second_tower_condition_1} and \eqref{eq:second_tower_condition_2} are satisfied with $\gamma = -3h$.
For $\alpha = 1/2$ and $v=t$, Proposition~\ref{prop:second_tower} yields a second tower of exact eigenstates
given by
\begin{align}
    \ket{\tilde T_n}
    &= -\frac{5t}{2} (\hat Q^\dagger)^n \hat B^\dagger\ket{S_0}, \\
    E_n^{(2)} &= h \left[\frac{L}{2} - 3(n+1)\right].
\end{align}
The root state $\ket{\tilde T_0}$ is a staggered superposition of the configurations $\uparrow\uparrow\downarrow\uparrow$
and $\uparrow\downarrow\uparrow\uparrow$ in the fully down-polarized background.
The higher states are generated by adding $n$ trimers to this root state.
To distinguish the two towers, we introduce the spatial reflection operator $\hat l$ defined by $\hat l\hat S^+_j \hat l^{-1}=\hat S^+_{-j}$.
Since
\begin{align}
    \hat l \hat Q^\dagger \hat l^{-1}
    &= \hat Q^\dagger,\\
    \hat l \hat B^\dagger \hat l^{-1}
    &=-\hat B^\dagger,
\end{align}
the states in the original and second towers are even and odd under spatial reflection, respectively.
Consequently, $\braket*{S_m}{\tilde T_n}=0$ for all $m$ and $n$.
The momentum of $\ket{\tilde T_n}$ is $(n+1)\pi$ modulo $2\pi$.
The second tower is nonzero in the range
\begin{align}
    0 \leq n \leq \left\lfloor\frac{L-6}{3}\right\rfloor.
\end{align}
Within this range, the configuration with up spins at sites $\{1,2,4\} \cup \{6,7,\ldots,3n+5\}$ has a nonzero
coefficient because its decomposition into one split trimer and $n$ ordinary trimers is unique.
Beyond this range, the states contain at most two down spins.
Since the corresponding momentum sectors are even under spatial reflection, the reflection-odd states $\ket{\tilde T_n}$ vanish.
\section{Summary and discussion}\label{sec:summary}
In this work, we have proposed a method for constructing a second tower of exact eigenstates of a given Hamiltonian
from a known tower of QMBS.
Starting from an RSGA, we derived sufficient conditions on an operator that generates a second tower with the same ladder
operator and energy spacing as the original tower.
As a candidate for such an operator, we introduced the tower-bridge operator, defined as a weighted sum of commutators
between the local terms of the original ladder operator and those of the Hamiltonian.
This construction does not require prior knowledge of the root state or the wave functions of the second tower.
We applied our construction to six models hosting QMBS towers associated with an RSGA.
For the spin-1 XY, Fermi-Hubbard, DH, and DWC models, the tower-bridge operator reproduces
previously known second towers.
For the Onsager scar model, the resulting states coincide with those previously constructed as exact eigenstates
of a different Hamiltonian using the Onsager algebra. 
We showed that these states also form a tower of exact eigenstates of the Hamiltonian considered in this work.
Furthermore, for a deformation of the trimer model, we constructed a previously unknown tower of exact eigenstates
by explicitly verifying the two sufficient conditions.
These results demonstrate that our construction provides a common way to reproduce known towers and to identify
additional towers in models with known QMBS.
An important open question is under what conditions the tower-bridge construction succeeds.
Although we have derived sufficient conditions for an operator to generate a second tower, we have not
established general conditions under which the tower-bridge operator satisfies them.
For a class of Hamiltonians whose original tower is a maximal-spin SU(2) multiplet, Appendix~\ref{app:su2_towers}
gives sufficient conditions on the local interactions for $\hat J^\dagger$ to generate a second tower.
Moreover, as illustrated by the deformed trimer model, the tower-bridge operator depends on the choice of local
terms even when the Hamiltonian itself is unchanged.
It would therefore be desirable to establish a general theorem that determines the existence of a second tower
directly from the algebraic relations between the local terms of the Hamiltonian and those of the original
ladder operator, without examining each model separately.
Another direction is to extend our construction to pyramids of QMBS, such as those found in the DH and domain wall
conserving models.
In these models, the second towers obtained in this work constitute part of the known QMBS pyramids.
These results suggest the possibility of generating all the towers of a QMBS pyramid from a single RSGA tower 
by recursively constructing tower-bridge operators. 
Establishing a general formulation of such a recursive construction and identifying the conditions under which
it generates the entire pyramid are left for future work.
\section*{Acknowledgements}
The authors thank H. Katsura for helpful discussions. This work was supported by JSPS KAKENHI Grant No.~JP25K00215 (M.K.) and JST ASPIRE No. JPMJAP24C2 (M.K.).
\section*{Data Availability}
No data were created or analyzed in this study.
\section*{AI Use Disclosure}
ChatGPT (OpenAI; GPT-5.6, GPT-6, and GPT-6.2) was used to assist with mathematical derivations and proofs, 
analytical calculations for specific models, and the preparation of the manuscript.
The authors directed the use of ChatGPT, independently verified the 
derivations and calculations, reviewed and revised the generated text, 
and take full responsibility for the content of this manuscript.
\appendix
\section{AKLT model}\label{app:aklt}
As an example where the tower-bridge construction fails, we consider the spin-1 AKLT model~\cite{affleck1987RigorousResults,affleck1988ValenceBond,tasaki2020PhysicsMathematics} on a 
periodic chain of even length $L$.
The Hamiltonian is given by
\begin{align}
    \hat H = J\sum_{j=1}^L \hat P_{j,j+1}^{(2)},
\end{align}
where $J~(>0)$ is an interaction strength and $\hat P_{j,j+1}^{(s)}$ denotes the projector onto the two-site subspace with total spin $s$.
The AKLT model satisfies the RSGA-2 conditions with
\begin{align}
    \hat Q^\dagger &= \sum_{j=1}^L \hat q^\dagger_j, \\
    \hat q^\dagger_j &= \frac{(-1)^j}{2} (\hat S^+_j)^2,
\end{align}
and the AKLT ground state $\ket{S_0}$ as the root state~\cite{moudgalya2018ExactExcited,moudgalya2020$ensurematheta$pairingHubbard}.
The nonzero states $\ket{\tilde S_n} = (\hat Q^\dagger)^n \ket{S_0}$ satisfy
\begin{align}
    \hat H\ket{\tilde S_n} &= 2n J \ket{\tilde S_n}, \\
    \sum_{j=1}^L \hat S^z_j \ket{\tilde S_n} &= 2n \ket{\tilde S_n}.
\end{align}
We therefore decompose the Hamiltonian into $\hat H_0 = \sum_j \hat h_j$ and $\hat H_{\mathrm{SG}} = J\sum_j \hat S^z_j$,
with
\begin{align}
    \hat h_j = J\left[\hat P_{j,j+1}^{(2)} - \frac{1}{2}(\hat S^z_j + \hat S^z_{j+1})\right],
\end{align}
so that $\hat H_0\ket{\tilde S_n} = 0$.
The tower-bridge operator is then given by
\begin{align}
    \hat J^\dagger &= \sum_{j=1}^L [\hat q^\dagger_{j+1}, \hat h_j]\notag \\
                   &=J\left(\hat Q^\dagger + \sum_{j=1}^L [\hat q^\dagger_{j+1}, \hat P_{j,j+1}^{(2)}]\right).
                   \label{eq:tower_bridge_aklt}
\end{align}
To show that condition \eqref{eq:second_tower_condition_1} fails, it is sufficient to consider the state
$\ket{\tilde T_0}=\hat J^\dagger \ket{S_0}$.
For this calculation, $\ket{S_0}$ denotes the unnormalized matrix product state (MPS) for the AKLT ground state with local matrices~\cite{tasaki2020PhysicsMathematics}
\begin{align}
    A^+ = \sqrt{2}\sigma^+, \quad A^0 = -\sigma^z, \quad A^- = -\sqrt{2}\sigma^-,
\end{align}
where $\sigma^\alpha$ ($\alpha=x,y,z$) are the Pauli matrices and $\sigma^\pm = (\sigma^x \pm i\sigma^y)/2$.
Applying Eq.~\eqref{eq:tower_bridge_aklt} to this MPS, we find that $\ket{\tilde T_0}$ is given by
a staggered sum of MPSs in which the two-site tensor $A^{m_j} A^{m_{j+1}}$ is replaced by
\begin{align}
    B^{m_j,m_{j+1}} = -J\delta_{m_j,+}\delta_{m_{j+1},+} \mathbf{1},
\end{align}
where $\mathbf{1}$ is the identity matrix.
For even $L \geq 6$, consider the product state
\begin{align}
    \ket{\phi} = \ket{-} \otimes\ket{0}^{\otimes(L-4)}\otimes \ket{+++}.
\end{align}
A direct evaluation gives
\begin{align}
    \braket*{\phi}{\tilde T_0} &= 0, \\
    \bra{\phi} \hat P_{j,j+1}^{(2)} \ket{\tilde T_0}
                               &= \begin{cases}
                                   J & (j=L-3), \\
                                   -J/3 & (j=L), \\
                                   0 & (\text{otherwise}).
                               \end{cases}
\end{align}
Here, we note that $|\tilde{T}_0\rangle$ has a dimension of energy because $\hat{J}^{\dagger}$ has the dimension of energy. Consequently, we obtain
\begin{align}
    \bra{\phi}\hat H\ket{\tilde T_0} = \frac{2}{3}J^2 \neq 0.
\end{align}
Thus, $\ket{\tilde T_0}$ is not an eigenstate of $\hat H$, and condition \eqref{eq:second_tower_condition_1}
is not satisfied. 
\section{Scalar spin chirality model}\label{app:scalar_spin_chirality}
As another example, we consider the spin-1 scalar spin chirality model~\cite{sanadaQuantumManybodyScars2023} under periodic boundary conditions.
The Hamiltonian is given by $\hat H= \hat H_0 + \hat H_{\mathrm{SG}}$, where
\begin{align}
    \hat H_0 &= \sum_{j=1}^L \hat h_j, \\
    \hat h_j &= J\hat{\bm S}_j \cdot (\hat{\bm S}_{j+1} \times \hat{\bm S}_{j+2}), \\
    \hat H_{\mathrm{SG}} &= h \sum_{j=1}^L \hat S^z_j,
\end{align}
where $J$ is an interaction strength.
This model satisfies the RSGA-2 conditions with the ladder operator
\begin{align}
    \hat Q^\dagger = \sum_{j=1}^L \hat q^\dagger_j, \quad \hat q^\dagger_j = \frac{1}{2}(\hat S^+_j)^2,
\end{align}
and the root state $\ket{S_0} = \bigotimes_{j=1}^L\ket{-}$~\cite{sanadaQuantumManybodyScars2023}.
The states $\ket{\tilde S_n}=(\hat Q^\dagger)^n\ket{S_0}$ satisfy $\hat H_0\ket{\tilde S_n}=0$.
For these local terms, Eq.~\eqref{eq:tower_bridge_operator} gives
\begin{align}
    \hat J^\dagger
    = \sum_{j=1}^L \left([\hat q^\dagger_{j+1}, \hat h_j] + 2[\hat q^\dagger_{j+2}, \hat h_j]\right),
\end{align}
and its action on the root state yields
\begin{align}
    \ket{\tilde T_0}
    &= \hat J^\dagger\ket{S_0}\notag \\
    &= iJ\sum_{j=1}^L \left(\hat S^+_j \hat S^+_{j+1} - \hat S^+_j \hat S^+_{j+2} \right)\ket{S_0}.
\end{align}
Unlike in the AKLT model, the state $\ket{\tilde T_0}$ is an exact eigenstate satisfying 
\begin{align}
    \hat H_0\ket{\tilde T_0} &= 0, \\
    \hat H\ket{\tilde T_0} &= h(2-L)\ket{\tilde T_0}.
\end{align}
However, this property does not extend to the higher states generated by $\hat J^\dagger$.
To see this, we consider $\ket{\tilde T_1}=\hat J^\dagger\hat Q^\dagger\ket{S_0}$ and the product state
\begin{align}
    \ket{\phi}
    = \ket{0,+,-,0}\otimes \ket{-}^{\otimes(L-4)}.
\end{align}
For $L \geq 8$, a direct calculation gives
\begin{align}
    \braket*{\phi}{\tilde T_1} &= 0, \\
    \bra{\phi}\hat H_0 \ket{\tilde T_1} &= 2J^2.
\end{align}
Since $\hat H_{\mathrm{SG}}\ket{\tilde T_1} = h(4-L) \ket{\tilde T_1}$, these relations imply that $\ket{\tilde T_1}$
is not an eigenstate of $\hat H$.
Therefore, condition \eqref{eq:second_tower_condition_1} is not satisfied, despite the fact that 
$\hat J^\dagger$ generates an exact eigenstate from the original root state.
\section{Entanglement entropy of the second towers}\label{app:trimer_entanglement}
In this appendix, we derive an upper bound on the bipartite entanglement entropy of the states generated by the
tower-bridge operator.
We first consider the bond dimension of the original QMBS states.
For a bipartition of the chain into contiguous subsystems $A$ and $B$, the ladder operator can be decomposed as
\begin{align}
    \hat Q^\dagger = \hat Q^\dagger_A + \hat Q^\dagger_B + \hat Q^\dagger_{\partial},
\end{align}
where $\hat Q^\dagger_A$ and $\hat Q^\dagger_B$ act only on subsystems $A$ and $B$, respectively, and
$\hat Q^\dagger_{\partial}$ consists of the local terms whose supports cross the boundaries between them.
In all six models considered in Sec.~\ref{sec:applications}, the local ladder operators commute with each other and satisfy
$(\hat q_j^\dagger)^2=0$.
Since $\hat Q^\dagger_{\partial}$ contains only a finite number $m$ of local terms independent of $L$,
we have $(\hat Q^\dagger_{\partial})^{m+1}=0$.
The multinomial expansion therefore gives
\begin{align}
    &(\hat Q^\dagger)^n \notag\\
    &= \sum_{b=0}^{\min(n,m)} \sum_{a=0}^{n-b} \frac{n!}{a!b!(n-a-b)!} (\hat Q^\dagger_A)^a (\hat Q^\dagger_B)^{n-a-b}
    (\hat Q^\dagger_{\partial})^b.
\end{align}
Each term in this expansion has an operator Schmidt rank bounded by a constant independent of $L$ and $n$,
since $(\hat Q^\dagger_{\partial})^b$ acts only on a finite number of sites.
Thus, $(\hat Q^\dagger)^n$ admits a matrix product operator (MPO) representation with bond dimension
$\chi_Q = O(n+1)$.
Since the root state $\ket{S_0}$ is a product state, the original QMBS state $\ket{S_n}$ admits an MPS representation with bond dimension
\begin{align}
    \chi_{S_n} \leq \chi_Q = O(n+1).
\end{align}
We next consider the bond dimension of the states in the second tower.
Since the tower-bridge operator $\hat J^\dagger$ is a sum of finite-range local operators, it admits a
decomposition
\begin{align}
    \hat J^\dagger = \hat J^\dagger_A + \hat J^\dagger_B + \hat J^\dagger_{\partial},
\end{align}
in the same manner as $\hat Q^\dagger$.
The first two terms have operator Schmidt rank at most one, while the operator Schmidt rank of $\hat J^\dagger_{\partial}$
is bounded by a constant independent of $L$.
Therefore, $\hat J^\dagger$ admits an MPO representation with bond dimension $\chi_J = O(1)$.
Since $\ket{\tilde T_n} = \hat J^\dagger \ket{\tilde S_n}$, the MPS bond dimension of the resulting state
satisfies
\begin{align}
    \chi_{T_n} \leq \chi_J \chi_{S_n} = O(n+1).
\end{align}
For each nonzero $\ket{\tilde T_n}$, let $\ket{T_n}$ denote the corresponding normalized state.
The bipartite entanglement entropy is then bounded by
\begin{align}
    S_A(T_n)
    &\coloneq -\mathrm{Tr}_A \left(\hat \rho_A \ln \hat \rho_A \right) \leq \ln \chi_{T_n} = O(\ln L),
\end{align}
where $\hat \rho_A = \mathrm{Tr}_B\ket{T_n}\bra{T_n}$, and we have used $n \leq L$.
Thus, the entanglement entropy of the states in the second towers grows at most logarithmically
with the system size.
\section{Sufficient conditions for the tower-bridge construction in SU(2) towers}\label{app:su2_towers}
In this appendix, we consider a class of Hamiltonians for which the original tower forms an irreducible
representation of SU(2), and derive local conditions under which the tower-bridge construction succeeds.
We consider a periodic chain of even length $L\geq 6$, with the local Hilbert space
\begin{align}
    \mathcal{H}_{\mathrm{loc}}
    = V_{1/2} \oplus V_0^{\oplus k}
    = \mathrm{span}\{\ket{-},\ket{+}\} \oplus \mathcal{D},
\end{align}
where $V_s$ denotes the spin-$s$ irreducible representation of SU(2), and $\mathcal{D}$ is the $k$-dimensional
subspace consisting of SU(2) singlets.
We define the local operators
\begin{align}
    \hat q^\dagger_j
    &\coloneq (-1)^j \ket{+}\bra{-}_j, \\
    \hat q^z_j
    &\coloneq \ket{+}\bra{+}_j - \ket{-}\bra{-}_j.
\end{align}
The operators $\hat Q^\dagger = \sum_j \hat q^\dagger_j$, $\hat Q = (\hat Q^\dagger)^\dagger$, and 
$\hat Q^z = \frac{1}{2} \sum_j \hat q^z_j$ satisfy the SU(2) algebra
\begin{align}
    [\hat Q^\dagger, \hat Q] &= 2\hat Q^z, \\
    [\hat Q^z, \hat Q^\dagger] &= \hat Q^\dagger, \\
    [\hat Q^z, \hat Q] &= -\hat Q.
\end{align}
We consider a Hamiltonian $\hat H = \hat H_0 + \hat H_{\mathrm{SG}}$ with
\begin{align}
    \hat H_0 &= \sum_{j=1}^L \hat h_j, \\
    \hat H_{\mathrm{SG}} &= E_0 \hat{\bf 1} + \frac{\mathcal{E}}{2} \sum_{j=1}^L (\hat q^z_j + \hat {\bf 1})
    + \frac{\delta}{2} \sum_{j=1}^L \hat P_{\mathcal{D},j},
\end{align}
where $\hat P_{\mathcal{D},j}$ is the orthogonal projector onto $\mathcal{D}$ at site $j$, and $E_0$,
$\mathcal{E}$, and $\delta$ are real parameters.
We assume that $\hat h_j$ is a translationally invariant Hermitian nearest-neighbor interaction satisfying
\begin{align}
    [\hat h_j, \hat q^z_j + \hat q^z_{j+1}] &= 0, \\
    \hat h_j \ket{--}_{j,j+1} = \hat h_j \ket{++}_{j,j+1} &= 0, \\
    \hat h_j \left(\ket{+-}_{j,j+1} - \ket{-+}_{j,j+1}\right) &= 0.
\end{align}
The last two equations imply that $\hat h_j$ annihilates the local spin-1 multiplet with respect to the
SU(2) algebra defined above.
For the root state $\ket{S_0} = \bigotimes_{j=1}^L \ket{-}$, we have
\begin{align}
    e^{z\hat Q^\dagger}\ket{S_0} = \bigotimes_{j=1}^L \left(\ket{-}_j + (-1)^j z \ket{+}_j \right).
\end{align}
Since the two-site factors of this state belong to the local spin-1 multiplet, $\hat h_j e^{z\hat Q^\dagger}\ket{S_0}=0$
for all $j$ and $z \in \mathbb{C}$.
Consequently,
\begin{align}
    \hat H\ket{\tilde S_n}
    = (E_0 + n\mathcal{E}) \ket{\tilde S_n}.
\end{align}
The states $\{\ket{\tilde S_n}\}_{n=0}^L$ form a tower corresponding to the maximal-spin irreducible representation
$V_{L/2}$.
For the present class of Hamiltonians, the tower-bridge operator defined in Eq.~\eqref{eq:tower_bridge_operator}
reduces to 
\begin{align}
    \hat J^\dagger = \sum_{j=1}^L [\hat q^\dagger_{j+1}, \hat h_j].
\end{align}
We introduce the local SU(2) singlet state
\begin{align}
    \ket{b}\coloneq\frac{1}{\sqrt{2}}(\ket{+-}+\ket{-+}).
\end{align}
Since $\hat h_j$ conserves $\hat q^z_j + \hat q^z_{j+1}$ and annihilates the local spin-1 multiplet, its action
on $\ket{b}$ can be written as
\begin{align}
    \hat h_j \ket{b}_{j,j+1} = a\ket{b}_{j,j+1} + \ket{G}_{j,j+1},
\end{align}
where $a \in \mathbb{R}$ and $\ket{G} \in \mathcal{D} \otimes \mathcal{D}$.
To evaluate the action of $\hat J^\dagger$ on the original tower, we define
\begin{align}
    \ket{\Psi(z)} &\coloneq e^{z\hat Q^\dagger}\ket{S_0} = \bigotimes_{j=1}^L \ket{w_j(z)}, \\
    \ket{w_j(z)} &\coloneq \ket{-}_j + (-1)^j z \ket{+}_j.
\end{align}
Using $\hat h_j \ket{\Psi(z)}=0$, we obtain
\begin{align}
    &[\hat q_{j+1}^\dagger, \hat h_j]\ket{\Psi(z)}\notag \\
    &=\frac{(-1)^j}{\sqrt{2}} \left(a\ket{b}_{j,j+1} + \ket{G}_{j,j+1}\right)
    \bigotimes_{\ell \notin \{j,j+1\}} \ket{w_\ell (z)}.
\end{align}
The contribution proportional to $a$ vanishes upon summation over $j$, since
\begin{align}
    \sum_{j=1}^L
    (\hat q^\dagger_j - \hat q^\dagger_{j+1}) \ket{\Psi(z)} = 0.
\end{align}
Consequently, we find
\begin{align}
    \hat J^\dagger \ket{\Psi(z)} = \frac{1}{\sqrt{2}} \sum_{j=1}^L (-1)^j \ket{G}_{j,j+1}
    \bigotimes_{\ell \notin \{j,j+1\}}\ket{w_\ell (z)}.
\end{align}
Since $\hat q^\dagger_j$ annihilates every state in $\mathcal{D}$, the right-hand side is equal to
$e^{z\hat Q^\dagger}\hat J^\dagger\ket{S_0}$.
Comparing the coefficients of $z^n$, we obtain
\begin{align}
    \ket{\tilde T_n}
    &= \hat J^\dagger\ket{\tilde S_n}\notag\\
    &= (\hat Q^\dagger)^n \hat J^\dagger\ket{S_0}, \\
    [\hat J^\dagger, \hat Q^\dagger]\hat P_{\mathrm{scar}}
    &= 0.
\end{align}
Thus, condition \eqref{eq:second_tower_condition_2} is automatically satisfied under the assumptions above.
For $\ket{G}\neq 0$, the root state $\ket{\tilde T_0}$ satisfies
\begin{align}
    \hat Q\ket{\tilde T_0} &= 0, \\
    \hat Q^z\ket{\tilde T_0} &= -\left(\frac{L}{2} - 1 \right) \ket{\tilde T_0}.
\end{align}
Therefore, the generated states form an SU(2) multiplet with total spin $L/2 - 1$.
Their squared norms are given by
\begin{align}
    \braket*{\tilde T_n} = \frac{L}{2} (n!)^2 \binom{L-2}{n}\braket{G},
\end{align}
and hence they are nonzero for $0 \leq n \leq L-2$.
Since the original tower belongs to $V_{L/2}$, the generated states are orthogonal to all states in the 
original tower.
We next derive the conditions under which the states $\ket{\tilde T_n}$ are eigenstates of $\hat H_0$.
Since $\hat h_j$ conserves $\hat q^z_j+\hat q^z_{j+1}$, it can be decomposed into blocks according to the 
eigenvalues of this operator.
In the sectors with eigenvalues $\sigma = \pm 1$, we write the corresponding blocks in the ordered basis
$\{\ket{\sigma,\mu}\}_{\mu=1}^k \cup \{\ket{\mu,\sigma}\}_{\mu=1}^k$ as
\begin{align}
    h^{(\sigma)}
    = \begin{pmatrix}
        A_\sigma & T_\sigma \\
        T_\sigma^\dagger & B_\sigma
    \end{pmatrix},
\end{align}
where $\{\ket{\mu}\}_{\mu=1}^k$ is an orthonormal basis of $\mathcal{D}$, and $A_\sigma$ and $B_\sigma$
are Hermitian matrices.
In the sector with eigenvalue zero, excluding the spin-1 state annihilated by $\hat h_j$, the corresponding
block in $\mathrm{span}\{\ket{b}\}\oplus(\mathcal{D}\otimes\mathcal{D})$ is given by
\begin{align}
    h^{(0)}
    = \begin{pmatrix}
        a & \bra{G} \\
        \ket{G} & K
    \end{pmatrix},
\end{align}
where $K$ is a Hermitian matrix acting on $\mathcal{D}\otimes \mathcal{D}$.
We also define the coefficient matrix $G$ by
\begin{align}
    \ket{G} = \sum_{\mu,\nu=1}^k G_{\mu\nu}\ket{\mu\nu}.
\end{align}
When $\hat H_0$ acts on $\ket{\tilde T_n}$, only the three bonds overlapping the two adjacent singlet sites
contribute.
The action on the bond containing both singlets is given by
\begin{align}
    h^{(0)}\ket{G} = \braket*{G} \ket{b} + K\ket{G}.
\end{align}
The contribution proportional to $\ket{b}$ vanishes upon summation over the bond positions, as in the
derivation of $\hat J^\dagger\ket{\Psi(z)}$.
The contributions in which two singlet sites remain adjacent are determined by
\begin{align}
    \left(K + A_\sigma\otimes \mathbf{1} + \mathbf{1} \otimes B_\tau\right) \ket{G},
\end{align}
where $\sigma, \tau = \pm 1$ denote the states immediately to the left and right of the singlet pair,
respectively, and $\mathbf{1}$ is the identity matrix.
On the other hand, a configuration with two singlet sites at $j$ and $j+2$ can be generated from either
the pair at $(j,j+1)$ or that at $(j+1, j+2)$.
Since these two contributions have opposite staggered signs, their resultant coefficient matrix is 
proportional to
\begin{align}
    GT_\sigma^{\mathrm{T}} - T_\sigma^\dagger G,
\end{align}
where $\sigma$ denotes the state at the intervening site.
Consequently, the relation $\hat H_0\ket{\tilde T_n} = \varepsilon\ket{\tilde T_n}$ holds for all 
$0 \leq n \leq L - 2$ if and only if the following conditions hold for all $\sigma,\tau\in\{+1,-1\}$:
\begin{align}
    GT_\sigma^{\mathrm{T}}
    &= T_\sigma^\dagger G, \\
    \left(K + A_\sigma\otimes \mathbf{1} + \mathbf{1} \otimes B_\tau\right) \ket{G}
    &= \varepsilon\ket{G}.
    \label{eq:su2_tower_condition}
\end{align}
In fact, these conditions also follow from the eigenstate property of any single intermediate state
$\ket{\tilde T_n}$ with $1 \leq n \leq L-3$.
For such a state, both configurations of the site between the separated singlets occur with nonzero
coefficients.
Furthermore, at least three of the four possible pairs $(\sigma,\tau)$ occur around the adjacent singlets.
Taking differences with one sign fixed shows that the vector is independent of each sign, so all four
pairs yield $\varepsilon\ket{G}$.
Thus, the eigenstate property of a single intermediate state implies that of the entire tower.
Under the local conditions derived above, the states $\ket{\tilde T_n}$ satisfy $\hat H_0\ket{\tilde T_n}=\varepsilon\ket{\tilde T_n}$.
Since each configuration in $\ket{\tilde T_n}$ contains $n$ sites in $\ket{+}$, $L-n-2$ sites in $\ket{-}$,
and two sites in $\mathcal{D}$, we have
\begin{align}
    \hat H_{\mathrm{SG}}\ket{\tilde T_n} = \left[E_0 + (n+1) \mathcal{E} + \delta \right]\ket{\tilde T_n}.
\end{align}
Combining this relation with $\hat H\ket{\tilde S_n} = (E_0 + n\mathcal{E}) \ket{\tilde S_n}$, we obtain
\begin{align}
    [\hat H, \hat J^\dagger]\hat P_{\mathrm{scar}} = (\mathcal{E} + \delta + \varepsilon) \hat J^\dagger \hat P_{\mathrm{scar}}.
\end{align}
Thus, both conditions \eqref{eq:second_tower_condition_1} and \eqref{eq:second_tower_condition_2} are 
satisfied with $\gamma = \mathcal{E} + \delta + \varepsilon$.
For $\ket{G}\neq 0$, it follows from Proposition~\ref{prop:second_tower} that the tower-bridge
operator generates a second tower of exact eigenstates with energy eigenvalues
\begin{align}
    E_n^{(2)} = E_0 + (n+1) \mathcal{E} + \delta + \varepsilon,
\end{align}
where $0 \leq n \leq L-2$.
The original and second towers belong to the spin-$L/2$ and spin-$(L/2-1)$ irreducible representations
of SU(2), respectively, and have the same energy spacing $\mathcal{E}$.
\bibliography{tower-bridge}

@article{adusmith2013PrethermalizationRevealed,
  title = {Prethermalization Revealed by the Relaxation Dynamics of Full Distribution Functions},
  author = {Adu Smith, D and Gring, M and Langen, T and Kuhnert, M and Rauer, B and Geiger, R and Kitagawa, T and Mazets, I and Demler, E and Schmiedmayer, J},
  year = 2013,
  month = jul,
  journal = {New J. Phys.},
  volume = {15},
  number = {7},
  pages = {075011},
  issn = {1367-2630},
  doi = {10.1088/1367-2630/15/7/075011},
  urldate = {2026-11-25},
  copyright = {http://iopscience.iop.org/info/page/text-and-data-mining},
  langid = {english}
}

@article{affleck1987RigorousResults,
  title = {Rigorous Results on Valence-Bond Ground States in Antiferromagnets},
  author = {Affleck, Ian and Kennedy, Tom and Lieb, Elliott H. and Tasaki, Hal},
  year = 1987,
  month = aug,
  journal = {Phys. Rev. Lett.},
  volume = {59},
  number = {7},
  pages = {799--802},
  publisher = {American Physical Society},
  doi = {10.1103/PhysRevLett.59.799},
  urldate = {2026-12-10},
  langid = {english}
}

@article{affleck1988ValenceBond,
  title = {Valence Bond Ground States in Isotropic Quantum Antiferromagnets},
  author = {Affleck, Ian and Kennedy, Tom and Lieb, Elliott H. and Tasaki, Hal},
  year = 1988,
  month = sep,
  journal = {Commun. Math. Phys.},
  volume = {115},
  number = {3},
  pages = {477--528},
  issn = {1432-0916},
  doi = {10.1007/BF01218021},
  urldate = {2026-12-10},
  langid = {english}
}

@article{bakr2009QuantumGas,
  title = {A Quantum Gas Microscope for Detecting Single Atoms in a {{Hubbard}}-Regime Optical Lattice},
  author = {Bakr, Waseem S. and Gillen, Jonathon I. and Peng, Amy and F{\"o}lling, Simon and Greiner, Markus},
  year = 2009,
  month = nov,
  journal = {Nature},
  volume = {462},
  number = {7269},
  pages = {74--77},
  publisher = {Nature Publishing Group},
  issn = {1476-4687},
  doi = {10.1038/nature08482},
  urldate = {2026-11-25},
  copyright = {2009 Macmillan Publishers Limited. All rights reserved},
  langid = {english}
}

@article{bargheer2009LongrangeDeformations,
  title = {Long-Range Deformations for Integrable Spin Chains},
  author = {Bargheer, Till and Beisert, Niklas and Loebbert, Florian},
  year = 2009,
  month = jun,
  journal = {J. Phys. A: Math. Theor.},
  volume = {42},
  number = {28},
  pages = {285205},
  issn = {1751-8121},
  doi = {10.1088/1751-8113/42/28/285205},
  urldate = {2026-12-10},
  langid = {english}
}

@article{basko2006MetalInsulator,
  title = {Metal--Insulator Transition in a Weakly Interacting Many-Electron System with Localized Single-Particle States},
  author = {Basko, D. M. and Aleiner, I. L. and Altshuler, B. L.},
  year = 2006,
  month = may,
  journal = {Ann. Phys.},
  volume = {321},
  number = {5},
  pages = {1126--1205},
  issn = {0003-4916},
  doi = {10.1016/j.aop.2005.11.014},
  urldate = {2026-11-25},
  langid = {english}
}

@article{bernien2017ProbingManybody,
  title = {Probing Many-Body Dynamics on a 51-Atom Quantum Simulator},
  author = {Bernien, Hannes and Schwartz, Sylvain and Keesling, Alexander and Levine, Harry and Omran, Ahmed and Pichler, Hannes and Choi, Soonwon and Zibrov, Alexander S. and Endres, Manuel and Greiner, Markus and Vuleti{\'c}, Vladan and Lukin, Mikhail D.},
  year = 2017,
  month = nov,
  journal = {Nature},
  volume = {551},
  number = {7682},
  pages = {579--584},
  publisher = {Nature Publishing Group},
  issn = {1476-4687},
  doi = {10.1038/nature24622},
  urldate = {2026-11-26},
  copyright = {2017 Macmillan Publishers Limited, part of Springer Nature. All rights reserved.},
  langid = {english}
}

@article{boltzmann1872FurtherStudies,
  title = {Weitere {{Studien}} \"Uber Das {{W\"armegleichgewicht}} Unter {{Gasmolek\"ulen}}},
  author = {Boltzmann, Ludwig},
  year = 1872,
  journal = {Sitzungsberichte Kais. Akad. Wiss., Math.-Naturwissenschaftliche Cl.},
  volume = {66},
  pages = {275--370},
  chapter = {II. Abtheilung},
  langid = {english}
}

@article{boltzmann1887,
  title = {Ueber Die Mechanischen {{Analogien}} Des Zweiten {{Hauptsatzes}} Der {{Thermodynamik}}},
  author = {Boltzmann, Ludwig},
  year = 1887,
  journal = {J. Reine Angew. Math.},
  volume = {100},
  pages = {201--212},
  langid = {english}
}

@article{cazalilla2006EffectSuddenly,
  title = {Effect of {{Suddenly Turning}} on {{Interactions}} in the {{Luttinger Model}}},
  author = {Cazalilla, M. A.},
  year = 2006,
  month = oct,
  journal = {Phys. Rev. Lett.},
  volume = {97},
  number = {15},
  pages = {156403},
  publisher = {American Physical Society},
  doi = {10.1103/PhysRevLett.97.156403},
  urldate = {2026-11-25},
  langid = {english}
}

@article{chen2021ObservationStrong,
  title = {Observation of {{Strong}} and {{Weak Thermalization}} in a {{Superconducting Quantum Processor}}},
  author = {Chen, Fusheng and Sun, Zheng-Hang and Gong, Ming and Zhu, Qingling and Zhang, Yu-Ran and Wu, Yulin and Ye, Yangsen and Zha, Chen and Li, Shaowei and Guo, Shaojun and Qian, Haoran and Huang, He-Liang and Yu, Jiale and Deng, Hui and Rong, Hao and Lin, Jin and Xu, Yu and Sun, Lihua and Guo, Cheng and Li, Na and Liang, Futian and Peng, Cheng-Zhi and Fan, Heng and Zhu, Xiaobo and Pan, Jian-Wei},
  year = 2021,
  month = jul,
  journal = {Phys. Rev. Lett.},
  volume = {127},
  number = {2},
  pages = {020602},
  publisher = {American Physical Society},
  doi = {10.1103/PhysRevLett.127.020602},
  urldate = {2026-11-26},
  langid = {english}
}

@article{cheneau2012LightconelikeSpreading,
  title = {Light-Cone-like Spreading of Correlations in a Quantum Many-Body System},
  author = {Cheneau, Marc and Barmettler, Peter and Poletti, Dario and Endres, Manuel and Schau{\ss}, Peter and Fukuhara, Takeshi and Gross, Christian and Bloch, Immanuel and Kollath, Corinna and Kuhr, Stefan},
  year = 2012,
  month = jan,
  journal = {Nature},
  volume = {481},
  number = {7382},
  pages = {484--487},
  publisher = {Nature Publishing Group},
  issn = {1476-4687},
  doi = {10.1038/nature10748},
  urldate = {2026-11-25},
  copyright = {2012 Springer Nature Limited},
  langid = {english}
}

@article{clos2016TimeResolvedObservation,
  title = {Time-{{Resolved Observation}} of {{Thermalization}} in an {{Isolated Quantum System}}},
  author = {Clos, Govinda and Porras, Diego and Warring, Ulrich and Schaetz, Tobias},
  year = 2016,
  month = oct,
  journal = {Phys. Rev. Lett.},
  volume = {117},
  number = {17},
  pages = {170401},
  publisher = {American Physical Society},
  doi = {10.1103/PhysRevLett.117.170401},
  urldate = {2026-11-26},
  langid = {english}
}

@article{deutsch1991QuantumStatistical,
  title = {Quantum Statistical Mechanics in a Closed System},
  author = {Deutsch, J. M.},
  year = 1991,
  month = feb,
  journal = {Phys. Rev. A},
  volume = {43},
  number = {4},
  pages = {2046--2049},
  publisher = {American Physical Society},
  doi = {10.1103/PhysRevA.43.2046},
  urldate = {2026-11-25},
  langid = {english}
}

@article{gornyi2005InteractingElectrons,
  title = {Interacting {{Electrons}} in {{Disordered Wires}}: {{Anderson Localization}} and {{Low}}-{$T$} {{Transport}}},
  shorttitle = {Interacting {{Electrons}} in {{Disordered Wires}}},
  author = {Gornyi, I. V. and Mirlin, A. D. and Polyakov, D. G.},
  year = 2005,
  month = nov,
  journal = {Phys. Rev. Lett.},
  volume = {95},
  number = {20},
  pages = {206603},
  publisher = {American Physical Society},
  doi = {10.1103/PhysRevLett.95.206603},
  urldate = {2026-11-25},
  langid = {english}
}

@article{gotta2022ExactManybody,
  title = {Exact Many-Body Scars Based on Pairs or Multimers in a Chain of Spinless Fermions},
  author = {Gotta, Lorenzo and Mazza, Leonardo and Simon, Pascal and Roux, Guillaume},
  year = 2022,
  month = dec,
  journal = {Phys. Rev. B},
  volume = {106},
  number = {23},
  pages = {235147},
  publisher = {American Physical Society},
  doi = {10.1103/PhysRevB.106.235147},
  urldate = {2026-12-01},
  langid = {english}
}

@article{grabowski1995StructureConservation,
  title = {Structure of the {{Conservation Laws}} in {{Quantum Integrable Spin Chains}} with {{Short Range Interactions}}},
  author = {Grabowski, M. P. and Mathieu, P.},
  year = 1995,
  month = nov,
  journal = {Ann. Phys.},
  volume = {243},
  number = {2},
  pages = {299--371},
  issn = {0003-4916},
  doi = {10.1006/aphy.1995.1101},
  urldate = {2026-12-10},
  langid = {english}
}

@article{greiner2002CollapseRevival,
  title = {Collapse and Revival of the Matter Wave Field of a {{Bose}}--{{Einstein}} Condensate},
  author = {Greiner, Markus and Mandel, Olaf and H{\"a}nsch, Theodor W. and Bloch, Immanuel},
  year = 2002,
  month = sep,
  journal = {Nature},
  volume = {419},
  number = {6902},
  pages = {51--54},
  publisher = {Nature Publishing Group},
  issn = {1476-4687},
  doi = {10.1038/nature00968},
  urldate = {2026-11-25},
  copyright = {2002 Macmillan Magazines Ltd.},
  langid = {english}
}

@article{gring2012RelaxationPrethermalization,
  title = {Relaxation and {{Prethermalization}} in an {{Isolated Quantum System}}},
  author = {Gring, M. and Kuhnert, M. and Langen, T. and Kitagawa, T. and Rauer, B. and Schreitl, M. and Mazets, I. and Adu Smith, D and Demler, E. and Schmiedmayer, J.},
  year = 2012,
  month = sep,
  journal = {Science},
  volume = {337},
  number = {6100},
  pages = {1318--1322},
  publisher = {American Association for the Advancement of Science},
  doi = {10.1126/science.1224953},
  urldate = {2026-11-25},
  langid = {english}
}

@article{hashimoto2026ConstructionAsymptotic,
  title = {Construction of Asymptotic Quantum Many-Body Scar States in the {$\mathrm{SU}(N)$} {{Hubbard}} Model},
  author = {Hashimoto, Daiki and Kunimi, Masaya and Nikuni, Tetsuro},
  year = 2026,
  month = apr,
  journal = {Phys. Rev. B},
  volume = {113},
  number = {15},
  pages = {155137},
  publisher = {American Physical Society},
  doi = {10.1103/35d7-qgx4},
  urldate = {2026-11-25},
  langid = {english}
}

@article{hofferberth2007NonequilibriumCoherence,
  title = {Non-Equilibrium Coherence Dynamics in One-Dimensional {{Bose}} Gases},
  author = {Hofferberth, S. and Lesanovsky, I. and Fischer, B. and Schumm, T. and Schmiedmayer, J.},
  year = 2007,
  month = sep,
  journal = {Nature},
  volume = {449},
  number = {7160},
  pages = {324--327},
  publisher = {Nature Publishing Group},
  issn = {1476-4687},
  doi = {10.1038/nature06149},
  urldate = {2026-11-25},
  copyright = {2007 Springer Nature Limited},
  langid = {english}
}

@article{hokkyo2026IntegrabilitySingle,
  title = {Integrability from a Single Conservation Law in Quantum Spin Chains},
  author = {Hokkyo, Akihiro},
  year = 2026,
  month = jul,
  journal = {Phys. Rev. B},
  volume = {114},
  number = {5},
  pages = {055108},
  publisher = {American Physical Society},
  doi = {10.1103/y66t-t8zw},
  urldate = {2026-12-15},
  langid = {english}
}

@article{iadecola2020QuantumManybody,
  title = {Quantum Many-Body Scar States with Emergent Kinetic Constraints and Finite-Entanglement Revivals},
  author = {Iadecola, Thomas and Schecter, Michael},
  year = 2020,
  month = jan,
  journal = {Phys. Rev. B},
  volume = {101},
  number = {2},
  pages = {024306},
  publisher = {American Physical Society},
  doi = {10.1103/PhysRevB.101.024306},
  urldate = {2026-12-01},
  langid = {english}
}

@article{ilievski2015CompleteGeneralized,
  title = {Complete {{Generalized Gibbs Ensembles}} in an {{Interacting Theory}}},
  author = {Ilievski, E. and De Nardis, J. and Wouters, B. and Caux, J.-S. and Essler, F. H. L. and Prosen, T.},
  year = 2015,
  month = oct,
  journal = {Phys. Rev. Lett.},
  volume = {115},
  number = {15},
  pages = {157201},
  publisher = {American Physical Society},
  doi = {10.1103/PhysRevLett.115.157201},
  urldate = {2026-11-25},
  langid = {english}
}

@article{islam2015MeasuringEntanglement,
  title = {Measuring Entanglement Entropy in a Quantum Many-Body System},
  author = {Islam, Rajibul and Ma, Ruichao and Preiss, Philipp M. and Tai, M. Eric and Lukin, Alexander and Rispoli, Matthew and Greiner, Markus},
  year = 2015,
  month = dec,
  journal = {Nature},
  volume = {528},
  number = {7580},
  pages = {77--83},
  publisher = {Nature Publishing Group},
  issn = {1476-4687},
  doi = {10.1038/nature15750},
  urldate = {2026-11-25},
  copyright = {2015 Springer Nature Limited},
  langid = {english}
}

@article{jurcevic2014QuasiparticleEngineering,
  title = {Quasiparticle Engineering and Entanglement Propagation in a Quantum Many-Body System},
  author = {Jurcevic, P. and Lanyon, B. P. and Hauke, P. and Hempel, C. and Zoller, P. and Blatt, R. and Roos, C. F.},
  year = 2014,
  month = jul,
  journal = {Nature},
  volume = {511},
  number = {7508},
  pages = {202--205},
  publisher = {Nature Publishing Group},
  issn = {1476-4687},
  doi = {10.1038/nature13461},
  urldate = {2026-11-26},
  copyright = {2014 Springer Nature Limited},
  langid = {english}
}

@article{kaplan2020ManyBodyDephasing,
  title = {Many-{{Body Dephasing}} in a {{Trapped-Ion Quantum Simulator}}},
  author = {Kaplan, Harvey B. and Guo, Lingzhen and Tan, Wen Lin and De, Arinjoy and Marquardt, Florian and Pagano, Guido and Monroe, Christopher},
  year = 2020,
  month = sep,
  journal = {Phys. Rev. Lett.},
  volume = {125},
  number = {12},
  pages = {120605},
  publisher = {American Physical Society},
  doi = {10.1103/PhysRevLett.125.120605},
  urldate = {2026-11-26},
  langid = {english}
}

@article{kaufman2016QuantumThermalization,
  title = {Quantum Thermalization through Entanglement in an Isolated Many-Body System},
  author = {Kaufman, Adam M. and Tai, M. Eric and Lukin, Alexander and Rispoli, Matthew and Schittko, Robert and Preiss, Philipp M. and Greiner, Markus},
  year = 2016,
  month = aug,
  journal = {Science},
  volume = {353},
  number = {6301},
  pages = {794--800},
  publisher = {American Association for the Advancement of Science},
  doi = {10.1126/science.aaf6725},
  urldate = {2026-11-25},
  langid = {english}
}

@article{khemani2020LocalizationHilbert,
  title = {Localization from {{Hilbert}} Space Shattering: {{From}} Theory to Physical Realizations},
  shorttitle = {Localization from {{Hilbert}} Space Shattering},
  author = {Khemani, Vedika and Hermele, Michael and Nandkishore, Rahul},
  year = 2020,
  month = may,
  journal = {Phys. Rev. B},
  volume = {101},
  number = {17},
  pages = {174204},
  publisher = {American Physical Society},
  doi = {10.1103/PhysRevB.101.174204},
  urldate = {2026-11-25},
  langid = {english}
}

@article{kinoshita2006QuantumNewtons,
  title = {A Quantum {{Newton}}'s Cradle},
  author = {Kinoshita, Toshiya and Wenger, Trevor and Weiss, David S.},
  year = 2006,
  month = apr,
  journal = {Nature},
  volume = {440},
  number = {7086},
  pages = {900--903},
  publisher = {Nature Publishing Group},
  issn = {1476-4687},
  doi = {10.1038/nature04693},
  urldate = {2026-11-25},
  copyright = {2006 Springer Nature Limited},
  langid = {english}
}

@article{kodama2023SpinParity,
  title = {Spin Parity Effects in a Monoaxial Chiral Ferromagnetic Chain},
  author = {Kodama, Sohei and Tanaka, Akihiro and Kato, Yusuke},
  year = 2023,
  month = jan,
  journal = {Phys. Rev. B},
  volume = {107},
  number = {2},
  pages = {024403},
  publisher = {American Physical Society},
  doi = {10.1103/PhysRevB.107.024403},
  urldate = {2026-12-10},
  langid = {english}
}

@article{kuhnert2013MultimodeDynamics,
  title = {Multimode {{Dynamics}} and {{Emergence}} of a {{Characteristic Length Scale}} in a {{One-Dimensional Quantum System}}},
  author = {Kuhnert, M. and Geiger, R. and Langen, T. and Gring, M. and Rauer, B. and Kitagawa, T. and Demler, E. and Adu Smith, D. and Schmiedmayer, J.},
  year = 2013,
  month = feb,
  journal = {Phys. Rev. Lett.},
  volume = {110},
  number = {9},
  pages = {090405},
  publisher = {American Physical Society},
  doi = {10.1103/PhysRevLett.110.090405},
  urldate = {2026-11-25},
  langid = {english}
}

@article{kunimi2024ProposalSimulating,
  title = {Proposal for Simulating Quantum Spin Models with the {{Dzyaloshinskii-Moriya}} Interaction Using {{Rydberg}} Atoms and the Construction of Asymptotic Quantum Many-Body Scar States},
  author = {Kunimi, Masaya and Tomita, Takafumi and Katsura, Hosho and Kato, Yusuke},
  year = 2024,
  month = oct,
  journal = {Phys. Rev. A},
  volume = {110},
  number = {4},
  pages = {043312},
  publisher = {American Physical Society},
  doi = {10.1103/PhysRevA.110.043312},
  urldate = {2026-11-26},
  langid = {english}
}

@article{langen2013LocalEmergence,
  title = {Local Emergence of Thermal Correlations in an Isolated Quantum Many-Body System},
  author = {Langen, T. and Geiger, R. and Kuhnert, M. and Rauer, B. and Schmiedmayer, J.},
  year = 2013,
  month = oct,
  journal = {Nat. Phys.},
  volume = {9},
  number = {10},
  pages = {640--643},
  publisher = {Nature Publishing Group},
  issn = {1745-2481},
  doi = {10.1038/nphys2739},
  urldate = {2026-11-25},
  copyright = {2013 Springer Nature Limited},
  langid = {english}
}

@article{langen2015ExperimentalObservation,
  title = {Experimental Observation of a Generalized {{Gibbs}} Ensemble},
  author = {Langen, Tim and Erne, Sebastian and Geiger, Remi and Rauer, Bernhard and Schweigler, Thomas and Kuhnert, Maximilian and Rohringer, Wolfgang and Mazets, Igor E. and Gasenzer, Thomas and Schmiedmayer, J{\"o}rg},
  year = 2015,
  month = apr,
  journal = {Science},
  volume = {348},
  number = {6231},
  pages = {207--211},
  publisher = {American Association for the Advancement of Science},
  doi = {10.1126/science.1257026},
  urldate = {2026-11-25},
  langid = {english}
}

@article{lin2019ExactQuantum,
  title = {Exact {{Quantum Many-Body Scar States}} in the {{Rydberg-Blockaded Atom Chain}}},
  author = {Lin, Cheng-Ju and Motrunich, Olexei I.},
  year = 2019,
  month = apr,
  journal = {Phys. Rev. Lett.},
  volume = {122},
  number = {17},
  pages = {173401},
  publisher = {American Physical Society},
  doi = {10.1103/PhysRevLett.122.173401},
  urldate = {2026-11-26},
  langid = {english}
}

@article{mark2020$ensurematheta$pairingStates,
  title = {{$\ensuremath{\eta}$}-Pairing States as True Scars in an Extended {{Hubbard}} Model},
  author = {Mark, Daniel K. and Motrunich, Olexei I.},
  year = 2020,
  month = aug,
  journal = {Phys. Rev. B},
  volume = {102},
  number = {7},
  pages = {075132},
  publisher = {American Physical Society},
  doi = {10.1103/PhysRevB.102.075132},
  urldate = {2026-11-26},
  langid = {english}
}

@article{mark2020UnifiedStructure,
  title = {Unified Structure for Exact Towers of Scar States in the {{Affleck-Kennedy-Lieb-Tasaki}} and Other Models},
  author = {Mark, Daniel K. and Lin, Cheng-Ju and Motrunich, Olexei I.},
  year = 2020,
  month = may,
  journal = {Phys. Rev. B},
  volume = {101},
  number = {19},
  pages = {195131},
  publisher = {American Physical Society},
  doi = {10.1103/PhysRevB.101.195131},
  urldate = {2026-11-26},
  langid = {english}
}

@article{mohapatra2026AdditionalQuantum,
  title = {Additional Quantum Many-Body Scars of the Spin-1 {$XY$} Model with {{Fock}}-Space Cages and Commutant Algebras},
  author = {Mohapatra, Sashikanta and Moudgalya, Sanjay and Balram, Ajit C.},
  year = 2026,
  month = feb,
  journal = {Phys. Rev. B},
  volume = {113},
  number = {5},
  pages = {054310},
  publisher = {American Physical Society},
  doi = {10.1103/4tv9-q7g7},
  urldate = {2026-11-26},
  langid = {english}
}

@article{moudgalya2018EntanglementExact,
  title = {Entanglement of Exact Excited States of {{Affleck-Kennedy-Lieb-Tasaki}} Models: {{Exact}} Results, Many-Body Scars, and Violation of the Strong Eigenstate Thermalization Hypothesis},
  shorttitle = {Entanglement of Exact Excited States of {{Affleck-Kennedy-Lieb-Tasaki}} Models},
  author = {Moudgalya, Sanjay and Regnault, Nicolas and Bernevig, B. Andrei},
  year = 2018,
  month = dec,
  journal = {Phys. Rev. B},
  volume = {98},
  number = {23},
  pages = {235156},
  publisher = {American Physical Society},
  doi = {10.1103/PhysRevB.98.235156},
  urldate = {2026-11-26},
  langid = {english}
}

@article{moudgalya2018ExactExcited,
  title = {Exact Excited States of Nonintegrable Models},
  author = {Moudgalya, Sanjay and Rachel, Stephan and Bernevig, B. Andrei and Regnault, Nicolas},
  year = 2018,
  month = dec,
  journal = {Phys. Rev. B},
  volume = {98},
  number = {23},
  pages = {235155},
  publisher = {American Physical Society},
  doi = {10.1103/PhysRevB.98.235155},
  urldate = {2026-11-26},
  langid = {english}
}

@article{moudgalya2020$ensurematheta$pairingHubbard,
  title = {{$\ensuremath{\eta}$}-Pairing in {{Hubbard}} Models: {{From}} Spectrum Generating Algebras to Quantum Many-Body Scars},
  shorttitle = {{$\ensuremath{\eta}$}-Pairing in {{Hubbard}} Models},
  author = {Moudgalya, Sanjay and Regnault, Nicolas and Bernevig, B. Andrei},
  year = 2020,
  month = aug,
  journal = {Phys. Rev. B},
  volume = {102},
  number = {8},
  pages = {085140},
  publisher = {American Physical Society},
  doi = {10.1103/PhysRevB.102.085140},
  urldate = {2026-11-26},
  langid = {english}
}

@article{moudgalya2020LargeClasses,
  title = {Large Classes of Quantum Scarred {{Hamiltonians}} from Matrix Product States},
  author = {Moudgalya, Sanjay and O'Brien, Edward and Bernevig, B. Andrei and Fendley, Paul and Regnault, Nicolas},
  year = 2020,
  month = aug,
  journal = {Phys. Rev. B},
  volume = {102},
  number = {8},
  pages = {085120},
  publisher = {American Physical Society},
  doi = {10.1103/PhysRevB.102.085120},
  urldate = {2026-11-26},
  langid = {english}
}

@incollection{moudgalya2020ThermalizationItsa,
  title = {Thermalization and {{Its Absence}} within {{Krylov Subspaces}} of a {{Constrained Hamiltonian}}},
  booktitle = {Memorial {{Volume}} for {{Shoucheng Zhang}}},
  author = {Moudgalya, Sanjay and Prem, Abhinav and Nandkishore, Rahul and Regnault, Nicolas and Bernevig, B. Andrei},
  year = 2020,
  month = nov,
  pages = {147--209},
  publisher = {WORLD SCIENTIFIC},
  doi = {10.1142/9789811231711_0009},
  urldate = {2026-11-25},
  isbn = {978-981-12-3170-4},
  langid = {english}
}

@article{moudgalya2022HilbertSpacea,
  title = {Hilbert {{Space Fragmentation}} and {{Commutant Algebras}}},
  author = {Moudgalya, Sanjay and Motrunich, Olexei I.},
  year = 2022,
  month = mar,
  journal = {Phys. Rev. X},
  volume = {12},
  number = {1},
  pages = {011050},
  publisher = {American Physical Society},
  doi = {10.1103/PhysRevX.12.011050},
  urldate = {2026-12-11},
  langid = {english}
}

@article{moudgalya2024ExhaustiveCharacterization,
  title = {Exhaustive {{Characterization}} of {{Quantum Many-Body Scars Using Commutant Algebras}}},
  author = {Moudgalya, Sanjay and Motrunich, Olexei I.},
  year = 2024,
  month = dec,
  journal = {Phys. Rev. X},
  volume = {14},
  number = {4},
  pages = {041069},
  publisher = {American Physical Society},
  doi = {10.1103/PhysRevX.14.041069},
  urldate = {2026-11-26},
  langid = {english}
}

@article{neill2016ErgodicDynamics,
  title = {Ergodic Dynamics and Thermalization in an Isolated Quantum System},
  author = {Neill, C. and Roushan, P. and Fang, M. and Chen, Y. and Kolodrubetz, M. and Chen, Z. and Megrant, A. and Barends, R. and Campbell, B. and Chiaro, B. and Dunsworth, A. and Jeffrey, E. and Kelly, J. and Mutus, J. and O'Malley, P. J. J. and Quintana, C. and Sank, D. and Vainsencher, A. and Wenner, J. and White, T. C. and Polkovnikov, A. and Martinis, J. M.},
  year = 2016,
  month = nov,
  journal = {Nat. Phys.},
  volume = {12},
  number = {11},
  pages = {1037--1041},
  publisher = {Nature Publishing Group},
  issn = {1745-2481},
  doi = {10.1038/nphys3830},
  urldate = {2026-11-26},
  copyright = {2016 Springer Nature Limited},
  langid = {english}
}

@article{neumann1929BeweisErgodensatzes,
  title = {Beweis Des {{Ergodensatzes}} Und Des {{H-Theorems}} in Der Neuen {{Mechanik}}},
  author = {von Neumann, J.},
  year = 1929,
  month = jan,
  journal = {Z. Phys.},
  volume = {57},
  number = {1},
  pages = {30--70},
  issn = {0044-3328},
  doi = {10.1007/BF01339852},
  urldate = {2026-11-25},
  langid = {english}
}

@article{neyenhuis2017ObservationPrethermalization,
  title = {Observation of Prethermalization in Long-Range Interacting Spin Chains},
  author = {Neyenhuis, Brian and Zhang, Jiehang and Hess, Paul W. and Smith, Jacob and Lee, Aaron C. and Richerme, Phil and Gong, Zhe-Xuan and Gorshkov, Alexey V. and Monroe, Christopher},
  year = 2017,
  month = aug,
  journal = {Sci. Adv.},
  volume = {3},
  number = {8},
  pages = {e1700672},
  publisher = {American Association for the Advancement of Science},
  doi = {10.1126/sciadv.1700672},
  urldate = {2026-11-26},
  langid = {english}
}

@article{odea2020TunnelsTowers,
  title = {From Tunnels to Towers: {{Quantum}} Scars from {{Lie}} Algebras and {$q$}-Deformed {{Lie}} Algebras},
  shorttitle = {From Tunnels to Towers},
  author = {O'Dea, Nicholas and Burnell, Fiona and Chandran, Anushya and Khemani, Vedika},
  year = 2020,
  month = dec,
  journal = {Phys. Rev. Res.},
  volume = {2},
  number = {4},
  pages = {043305},
  publisher = {American Physical Society},
  doi = {10.1103/PhysRevResearch.2.043305},
  urldate = {2026-11-26},
  langid = {english}
}

@article{oganesyan2007LocalizationInteracting,
  title = {Localization of Interacting Fermions at High Temperature},
  author = {Oganesyan, Vadim and Huse, David A.},
  year = 2007,
  month = apr,
  journal = {Phys. Rev. B},
  volume = {75},
  number = {15},
  pages = {155111},
  publisher = {American Physical Society},
  doi = {10.1103/PhysRevB.75.155111},
  urldate = {2026-11-25},
  langid = {english}
}

@article{pai2019LocalizationFractonic,
  title = {Localization in {{Fractonic Random Circuits}}},
  author = {Pai, Shriya and Pretko, Michael and Nandkishore, Rahul M.},
  year = 2019,
  month = apr,
  journal = {Phys. Rev. X},
  volume = {9},
  number = {2},
  pages = {021003},
  publisher = {American Physical Society},
  doi = {10.1103/PhysRevX.9.021003},
  urldate = {2026-11-25},
  langid = {english}
}

@article{pakrouski2020ManyBodyScars,
  title = {Many-{{Body Scars}} as a {{Group Invariant Sector}} of {{Hilbert Space}}},
  author = {Pakrouski, K. and Pallegar, P. N. and Popov, F. K. and Klebanov, I. R.},
  year = 2020,
  month = dec,
  journal = {Phys. Rev. Lett.},
  volume = {125},
  number = {23},
  pages = {230602},
  publisher = {American Physical Society},
  doi = {10.1103/PhysRevLett.125.230602},
  urldate = {2026-11-26},
  langid = {english}
}

@article{pal2010ManybodyLocalization,
  title = {Many-Body Localization Phase Transition},
  author = {Pal, Arijeet and Huse, David A.},
  year = 2010,
  month = nov,
  journal = {Phys. Rev. B},
  volume = {82},
  number = {17},
  pages = {174411},
  publisher = {American Physical Society},
  doi = {10.1103/PhysRevB.82.174411},
  urldate = {2026-11-25},
  langid = {english}
}

@article{ren2021QuasisymmetryGroups,
  title = {Quasisymmetry {{Groups}} and {{Many-Body Scar Dynamics}}},
  author = {Ren, Jie and Liang, Chenguang and Fang, Chen},
  year = 2021,
  month = mar,
  journal = {Phys. Rev. Lett.},
  volume = {126},
  number = {12},
  pages = {120604},
  publisher = {American Physical Society},
  doi = {10.1103/PhysRevLett.126.120604},
  urldate = {2026-11-26},
  langid = {english}
}

@article{ren2022DeformedSymmetry,
  title = {Deformed Symmetry Structures and Quantum Many-Body Scar Subspaces},
  author = {Ren, Jie and Liang, Chenguang and Fang, Chen},
  year = 2022,
  month = feb,
  journal = {Phys. Rev. Res.},
  volume = {4},
  number = {1},
  pages = {013155},
  publisher = {American Physical Society},
  doi = {10.1103/PhysRevResearch.4.013155},
  urldate = {2026-11-26},
  langid = {english}
}

@article{richerme2014NonlocalPropagation,
  title = {Non-Local Propagation of Correlations in Quantum Systems with Long-Range Interactions},
  author = {Richerme, Philip and Gong, Zhe-Xuan and Lee, Aaron and Senko, Crystal and Smith, Jacob and {Foss-Feig}, Michael and Michalakis, Spyridon and Gorshkov, Alexey V. and Monroe, Christopher},
  year = 2014,
  month = jul,
  journal = {Nature},
  volume = {511},
  number = {7508},
  pages = {198--201},
  publisher = {Nature Publishing Group},
  issn = {1476-4687},
  doi = {10.1038/nature13450},
  urldate = {2026-11-26},
  copyright = {2014 Springer Nature Limited},
  langid = {english}
}

@article{rigol2007RelaxationCompletely,
  title = {Relaxation in a {{Completely Integrable Many-Body Quantum System}}: {{An Ab Initio Study}} of the {{Dynamics}} of the {{Highly Excited States}} of {{1D Lattice Hard-Core Bosons}}},
  shorttitle = {Relaxation in a {{Completely Integrable Many-Body Quantum System}}},
  author = {Rigol, Marcos and Dunjko, Vanja and Yurovsky, Vladimir and Olshanii, Maxim},
  year = 2007,
  month = feb,
  journal = {Phys. Rev. Lett.},
  volume = {98},
  number = {5},
  pages = {050405},
  publisher = {American Physical Society},
  doi = {10.1103/PhysRevLett.98.050405},
  urldate = {2026-11-25},
  langid = {english}
}

@article{rigol2008ThermalizationIts,
  title = {Thermalization and Its Mechanism for Generic Isolated Quantum Systems},
  author = {Rigol, Marcos and Dunjko, Vanja and Olshanii, Maxim},
  year = 2008,
  month = apr,
  journal = {Nature},
  volume = {452},
  number = {7189},
  pages = {854--858},
  publisher = {Nature Publishing Group},
  issn = {1476-4687},
  doi = {10.1038/nature06838},
  urldate = {2026-11-25},
  copyright = {2008 Springer Nature Limited},
  langid = {english}
}

@article{sala2020ErgodicityBreaking,
  title = {Ergodicity {{Breaking Arising}} from {{Hilbert Space Fragmentation}} in {{Dipole-Conserving Hamiltonians}}},
  author = {Sala, Pablo and Rakovszky, Tibor and Verresen, Ruben and Knap, Michael and Pollmann, Frank},
  year = 2020,
  month = feb,
  journal = {Phys. Rev. X},
  volume = {10},
  number = {1},
  pages = {011047},
  publisher = {American Physical Society},
  doi = {10.1103/PhysRevX.10.011047},
  urldate = {2026-11-25},
  langid = {english}
}

@article{sanadaQuantumManybodyScars2023,
  title = {Quantum Many-Body Scars in Spin Models with Multibody Interactions},
  author = {Sanada, Kazuyuki and Miao, Yuan and Katsura, Hosho},
  year = 2023,
  month = oct,
  journal = {Phys. Rev. B},
  volume = {108},
  number = {15},
  pages = {155102},
  publisher = {American Physical Society},
  doi = {10.1103/PhysRevB.108.155102},
  urldate = {2026-11-20},
  langid = {english}
}

@article{schecter2019WeakErgodicity,
  title = {Weak {{Ergodicity Breaking}} and {{Quantum Many-Body Scars}} in {{Spin-1}} {$XY$} {{Magnets}}},
  author = {Schecter, Michael and Iadecola, Thomas},
  year = 2019,
  month = oct,
  journal = {Phys. Rev. Lett.},
  volume = {123},
  number = {14},
  pages = {147201},
  publisher = {American Physical Society},
  doi = {10.1103/PhysRevLett.123.147201},
  urldate = {2026-11-26},
  langid = {english}
}

@article{schreiber2015ObservationManybody,
  title = {Observation of Many-Body Localization of Interacting Fermions in a Quasirandom Optical Lattice},
  author = {Schreiber, Michael and Hodgman, Sean S. and Bordia, Pranjal and L{\"u}schen, Henrik P. and Fischer, Mark H. and Vosk, Ronen and Altman, Ehud and Schneider, Ulrich and Bloch, Immanuel},
  year = 2015,
  month = aug,
  journal = {Science},
  volume = {349},
  number = {6250},
  pages = {842--845},
  publisher = {American Association for the Advancement of Science},
  doi = {10.1126/science.aaa7432},
  urldate = {2026-11-25},
  langid = {english}
}

@article{sherson2010SingleatomresolvedFluorescence,
  title = {Single-Atom-Resolved Fluorescence Imaging of an Atomic {{Mott}} Insulator},
  author = {Sherson, Jacob F. and Weitenberg, Christof and Endres, Manuel and Cheneau, Marc and Bloch, Immanuel and Kuhr, Stefan},
  year = 2010,
  month = sep,
  journal = {Nature},
  volume = {467},
  number = {7311},
  pages = {68--72},
  publisher = {Nature Publishing Group},
  issn = {1476-4687},
  doi = {10.1038/nature09378},
  urldate = {2026-11-25},
  copyright = {2010 Springer Nature Limited},
  langid = {english}
}

@article{shibata2020OnsagersScars,
  title = {Onsager's {{Scars}} in {{Disordered Spin Chains}}},
  author = {Shibata, Naoyuki and Yoshioka, Nobuyuki and Katsura, Hosho},
  year = 2020,
  month = may,
  journal = {Phys. Rev. Lett.},
  volume = {124},
  number = {18},
  pages = {180604},
  publisher = {American Physical Society},
  doi = {10.1103/PhysRevLett.124.180604},
  urldate = {2026-11-26},
  langid = {english}
}

@article{shiraishi2017SystematicConstruction,
  title = {Systematic {{Construction}} of {{Counterexamples}} to the {{Eigenstate Thermalization Hypothesis}}},
  author = {Shiraishi, Naoto and Mori, Takashi},
  year = 2017,
  month = jul,
  journal = {Phys. Rev. Lett.},
  volume = {119},
  number = {3},
  pages = {030601},
  publisher = {American Physical Society},
  doi = {10.1103/PhysRevLett.119.030601},
  urldate = {2026-11-26},
  langid = {english}
}

@article{smith2016ManybodyLocalization,
  title = {Many-Body Localization in a Quantum Simulator with Programmable Random Disorder},
  author = {Smith, J. and Lee, A. and Richerme, P. and Neyenhuis, B. and Hess, P. W. and Hauke, P. and Heyl, M. and Huse, D. A. and Monroe, C.},
  year = 2016,
  month = oct,
  journal = {Nat. Phys.},
  volume = {12},
  number = {10},
  pages = {907--911},
  publisher = {Nature Publishing Group},
  issn = {1745-2481},
  doi = {10.1038/nphys3783},
  urldate = {2026-11-26},
  copyright = {2016 Springer Nature Limited},
  langid = {english}
}

@article{srednicki1994ChaosQuantum,
  title = {Chaos and Quantum Thermalization},
  author = {Srednicki, Mark},
  year = 1994,
  month = aug,
  journal = {Phys. Rev. E},
  volume = {50},
  number = {2},
  pages = {888--901},
  publisher = {American Physical Society},
  doi = {10.1103/PhysRevE.50.888},
  urldate = {2026-11-25},
  langid = {english}
}

@book{tasaki2020PhysicsMathematics,
  title = {Physics and {{Mathematics}} of {{Quantum Many-Body Systems}}},
  author = {Tasaki, Hal},
  year = 2020,
  series = {Graduate {{Texts}} in {{Physics}}},
  publisher = {Springer International Publishing},
  address = {Cham},
  urldate = {2026-12-10},
  copyright = {http://www.springer.com/tdm},
  isbn = {978-3-030-41264-7 978-3-030-41265-4},
  langid = {english}
}

@article{trotzky2012ProbingRelaxation,
  title = {Probing the Relaxation towards Equilibrium in an Isolated Strongly Correlated One-Dimensional {{Bose}} Gas},
  author = {Trotzky, S. and Chen, Y.-A. and Flesch, A. and McCulloch, I. P. and Schollw{\"o}ck, U. and Eisert, J. and Bloch, I.},
  year = 2012,
  month = apr,
  journal = {Nat. Phys.},
  volume = {8},
  number = {4},
  pages = {325--330},
  publisher = {Nature Publishing Group},
  issn = {1745-2481},
  doi = {10.1038/nphys2232},
  urldate = {2026-11-25},
  copyright = {2012 Springer Nature Limited},
  langid = {english}
}

@article{turner2018QuantumScarred,
  title = {Quantum Scarred Eigenstates in a {{Rydberg}} Atom Chain: {{Entanglement}}, Breakdown of Thermalization, and Stability to Perturbations},
  shorttitle = {Quantum Scarred Eigenstates in a {{Rydberg}} Atom Chain},
  author = {Turner, C. J. and Michailidis, A. A. and Abanin, D. A. and Serbyn, M. and Papi{\'c}, Z.},
  year = 2018,
  month = oct,
  journal = {Phys. Rev. B},
  volume = {98},
  number = {15},
  pages = {155134},
  publisher = {American Physical Society},
  doi = {10.1103/PhysRevB.98.155134},
  urldate = {2026-11-26},
  langid = {english}
}

@article{turner2018WeakErgodicity,
  title = {Weak Ergodicity Breaking from Quantum Many-Body Scars},
  author = {Turner, C. J. and Michailidis, A. A. and Abanin, D. A. and Serbyn, M. and Papi{\'c}, Z.},
  year = 2018,
  month = jul,
  journal = {Nat. Phys.},
  volume = {14},
  number = {7},
  pages = {745--749},
  publisher = {Nature Publishing Group},
  issn = {1745-2481},
  doi = {10.1038/s41567-018-0137-5},
  urldate = {2026-11-26},
  copyright = {2018 The Author(s)},
  langid = {english}
}

@article{xu2018EmulatingManyBody,
  title = {Emulating {{Many-Body Localization}} with a {{Superconducting Quantum Processor}}},
  author = {Xu, Kai and Chen, Jin-Jun and Zeng, Yu and Zhang, Yu-Ran and Song, Chao and Liu, Wuxin and Guo, Qiujiang and Zhang, Pengfei and Xu, Da and Deng, Hui and Huang, Keqiang and Wang, H. and Zhu, Xiaobo and Zheng, Dongning and Fan, Heng},
  year = 2018,
  month = feb,
  journal = {Phys. Rev. Lett.},
  volume = {120},
  number = {5},
  pages = {050507},
  publisher = {American Physical Society},
  doi = {10.1103/PhysRevLett.120.050507},
  urldate = {2026-11-26},
  langid = {english}
}

@article{yang1989PairingOffdiagonal,
  title = {{\emph{{$\eta$}}} Pairing and Off-Diagonal Long-Range Order in a {{Hubbard}} Model},
  author = {Yang, Chen Ning},
  year = 1989,
  journal = {Phys. Rev. Lett.},
  volume = {63},
  number = {19},
  pages = {2144--2147},
  doi = {10.1103/PhysRevLett.63.2144},
  langid = {english}
}

@article{zhu2022ObservationThermalization,
  title = {Observation of {{Thermalization}} and {{Information Scrambling}} in a {{Superconducting Quantum Processor}}},
  author = {Zhu, Qingling and Sun, Zheng-Hang and Gong, Ming and Chen, Fusheng and Zhang, Yu-Ran and Wu, Yulin and Ye, Yangsen and Zha, Chen and Li, Shaowei and Guo, Shaojun and Qian, Haoran and Huang, He-Liang and Yu, Jiale and Deng, Hui and Rong, Hao and Lin, Jin and Xu, Yu and Sun, Lihua and Guo, Cheng and Li, Na and Liang, Futian and Peng, Cheng-Zhi and Fan, Heng and Zhu, Xiaobo and Pan, Jian-Wei},
  year = 2022,
  month = apr,
  journal = {Phys. Rev. Lett.},
  volume = {128},
  number = {16},
  pages = {160502},
  publisher = {American Physical Society},
  doi = {10.1103/PhysRevLett.128.160502},
  urldate = {2026-11-26},
  langid = {english}
}

@article{znidaric2008ManybodyLocalization,
  title = {Many-Body Localization in the {{Heisenberg}} {$XXZ$} Magnet in a Random Field},
  author = {{\v Z}nidari{\v c}, Marko and Prosen, Toma{\v z} and Prelov{\v s}ek, Peter},
  year = 2008,
  month = feb,
  journal = {Phys. Rev. B},
  volume = {77},
  number = {6},
  pages = {064426},
  publisher = {American Physical Society},
  doi = {10.1103/PhysRevB.77.064426},
  urldate = {2026-11-25},
  langid = {english}
}
\end{document}